\documentclass[10pt,prb,aps,longbibliography,twocolumn,superscriptaddress]{revtex4-2}
\usepackage{graphicx,xcolor,dcolumn,booktabs,bm,dsfont,comment,amssymb,mathtools,physics,tikz,colortbl,placeins}
\usepackage[unicode=true,colorlinks=true,linkcolor=blue,citecolor=blue,urlcolor=blue,breaklinks=true]{hyperref}
\usepackage[normalem]{ulem}
\usepackage{cleveref,orcidlink}

\DeclareUnicodeCharacter{2212}{\textendash}
\newcommand{\etal}{\textit{et al.}}

\newcommand{\rhomb}{\put(-2.5,-9){\circle*{2.3}}\put(2.5,-9){\circle*{2.3}}\put(2.5,-3){\circle*{2.3}}\put(-2.5,-3){\circle*{2.3}}}
\newcommand{\rhombH}{\begin{picture}(8.1,9)(-3.8,-8.1)\linethickness{0.7pt}\put(2.5,-9){\line(0,1){5}}\put(-2.5,-3){\line(0,-1){5}}\rhomb\end{picture}}
\newcommand{\rhombV}{\begin{picture}(8.1,9)(-3.8,-8.1)\linethickness{0.7pt}\put(-2.5,-9){\line(1,0){5}}\put(2.5,-3){\line(-1,0){5}}\rhomb\end{picture}}
\begin{document}
\normalem
\title{Symmetry-resolved gaps of the square-lattice quantum dimer model from neural-network-guided reptation quantum Monte Carlo}
\author{Ojasvi Sharma\,\orcidlink{0009-0005-3292-5563}}
\thanks{These authors contributed equally to this work.}
\affiliation{Indian Institute of Science Education and Research, Pune 411008, India}
\author{Sandipan Manna\,\orcidlink{0009-0005-2960-0186}}
\thanks{These authors contributed equally to this work.}
\affiliation{Indian Institute of Science Education and Research, Pune 411008, India}
\affiliation{Department of Physics, The Pennsylvania State University, University Park, Pennsylvania 16802, USA}
\author{G J Sreejith\,\orcidlink{0000-0000-0000-0000}}
\affiliation{Indian Institute of Science Education and Research, Pune 411008, India}
\begin{abstract}
The nature of the ground state of the square-lattice quantum dimer model below the Rokhsar-Kivelson (RK) point remains a subject of debate. We investigate this problem by computing symmetry-resolved excitation gaps on lattices of up to $32\times 32$ sites, combining group-equivariant convolutional neural network (GCNN) guiding wavefunctions with fixed-node continuous-time reptation quantum Monte Carlo. We develop a formulation of the fixed-node method for discrete systems that enables calculation of the lowest energies in symmetry sectors distinct from that of the global ground state. We also prove that GCNNs with real parameters are sufficient to represent arbitrary real wavefunctions, including sign-changing ones, in nontrivial symmetry sectors associated with irreducible representations having real characters. Resolving small excitation gaps requires exceptionally high accuracy that is generally hard to achieve due to variational biases. We show that GCNNs can accurately capture the wavefunction structure across nodal boundaries, enabling reliable estimates of these gaps through fixed-node based projection. Our results agree closely with previous non-variational estimates obtained using imaginary-time correlation functions on smaller lattices. We find evidence for columnar order up to $V/t{=}0.5$, with similar signatures persisting at $V/t{=}0.6$. Closer to the RK point, the excitation gaps associated with columnar and plaquette order remain nearly degenerate and exhibit approximate $L^{-2}$ scaling over the accessible system sizes, consistent with an extended regime of finite-size behavior governed by the RK critical point.
\end{abstract}
\maketitle
\section{Introduction}
Neural-network quantum states (NQS) are emerging as a versatile variational tool to study strongly correlated quantum many-body systems, including magnetic, interacting bosonic and electronic systems in solids, as well as molecular systems~\cite{doi:10.1126/science.aag2302, PhysRevB.96.205152, Medvidovi__2024, PhysRevB.100.125124, Choo2020, Nys2024, Yoshioka2021, Torlai2018}. 
NQS can be extended to higher-dimensional systems and can represent states beyond the area-law regime~\cite{leng_et_sarma}. They have been used to study challenging problems including fractional quantum Hall effects in real-space formulation beyond the lowest Landau level paradigm, frustrated $J_1$-$J_2$ models and doped 2D Hubbard models~\cite{PhysRevB.100.125124, doi:10.1126/science.aag2302, ma2026exploringfractionalquantumhall, 9qlr-jp6x, PhysRevLett.127.276402}. 
Harnessing the expressive power of NQS for effective study of quantum many-body systems remains an active area of research.

Recent work has explored different architectures and improved training strategies for neural networks (NNs).
Architectures such as hidden-fermion ans\"atze, transformers, neural backflow, and graph neural networks have expanded the range of wavefunction representations~\cite{t72h-tkcx,kessler2026basisfreeneuralnetworkgeminaljastrow,liao2026optimizationdynamicstransformerbackflow, Romero2025}. 
The search for more efficient training strategies has led to the development of kernel formulations of stochastic reconfiguration~\cite{Chen2024}, Kronecker-factored approximate curvature~\cite{martens2015optimizing,FermiNet}, efficient Monte Carlo strategies for estimating cost functions~\cite {zhang2025improvedenergieswavefunction, PhysRevB.104.104407}, and learnable optimal basis transformations~\cite{liu2026enhancingneuralnetworkvariationalmonte}. 
Known physical symmetries and constraints can be encoded into NQS architectures to improve their efficiency. 
For instance, Group Convolutional Neural Networks (GCNNs) transform covariantly under lattice symmetries~\cite{pmlr-v48-cohenc16,PhysRevB.108.054410,roth2021groupconvolutionalneuralnetworks} and can be used to learn symmetry-resolved ground-states~\cite{OjasviGCNN1}. 
More recently, foundation NQS have been introduced that take Hamiltonian parameters as input, allowing a single network to represent states across a family of Hamiltonians~\cite{Rende2025}. 
They have since been applied to ground-state calculations, phase identification, and the study of quantum critical behaviour in frustrated and disordered systems~\cite{Rende2025, viteritti2026quantumspinglasstwodimensional, sinibaldi2026designingstronglycorrelatedquantum}.

High accuracy in variational ground-state calculations is required in many-body problems, for instance, when extracting critical exponents or resolving small energy gaps between competing phases. 
Obtaining this accuracy with NQS can be challenging. 
Near a variational minimum, small energy gradients can be obscured by Monte Carlo noise or biased by incomplete sampling~\cite{Westerhout2020}. Stochastic reconfiguration based on poor energy estimates exacerbates the difficulties associated with solving large, ill-conditioned linear systems. Reducing statistical noise may require many samples. The choice of ansatz complexity presents an additional challenge; limited expressivity may leave a residual variational bias, whereas a more expressive ansatz can be harder to optimize. One approach is to refine the training steps themselves through better sampling during training~\cite{zhang2025improvedenergieswavefunction, LanczosForNQS}. Here we explore a different strategy in which we use the optimized NQS as a guiding wavefunction for a subsequent imaginary-time projection, thereby allowing the energy to be refined beyond the variational estimate. 
Similar hybrid strategies involving NQS and variants of quantum Monte Carlo (QMC) have been applied to ground-state search in spin systems~\cite{Inack2018,Parolini2019,Pilati2020, Brodoloni2024}, fermionic and molecular systems~\cite{Ren_2023,Xiao_2025}. 
Here, we extend this strategy to calculations of the lowest-energy states in nontrivial symmetry sectors. Here, a sign problem arises and an important role of the NQS in such cases is to accurately capture the sign structure of the many-body wavefunction.

In our previous work~\cite{OjasviGCNN1}, we demonstrated the ability of GCNNs to accurately represent the symmetry-sector-specific ground states of the square lattice quantum dimer model (QDM). GCNNs are NQSs that transform covariantly under irreducible representations of the lattice symmetry; ground states in each irrep are estimated by minimizing their energies. We presented extensive benchmarks comparing the GCNN with exact diagonalization (ED) and quantum Monte Carlo  results and demonstrated the sufficiency of a two-layer network. Inter-sector gaps estimated from these could be used to compare competing broken symmetry phases. However, establishing convergence and sufficiency of variational approaches can be challenging, as described above. 

In this work, we address this challenge by using the trained GCNN as the guiding wavefunction for a fixed-node continuous-time reptation quantum Monte Carlo (fnCTRQMC), which performs an imaginary-time projection for a finite time $\beta$. The global ground state belongs to the fully symmetric $A_1$ sector, in which the projection is sign-problem-free. Here the GCNN helps by reducing the $\beta$ required. However, for the remaining symmetry sectors, the primary role of the GCNN is to accurately learn the nodal structures in the wavefunction, as the quality of the result from fnCTRQMC depends on the accuracy of the wavefunction nodes~\cite{Westerhout2020,kessler2026basisfreeneuralnetworkgeminaljastrow}. 
We find that the GCNN provides sufficiently accurate nodal structures for fnCTRQMC to produce energies in close agreement with the symmetry-resolved projection Monte Carlo results of Ref.~\cite{Ralko2008} in systems with linear size up to $22$ and a range of parameters. Our calculations use systems of linear size up to $L{=}32$ and cover the most challenging region of the QDM phase diagram, namely $0.4{\leq}V{<}1$. For systems smaller than the correlation length scale $\xi_V$ the energy gap is strongly influenced by $z{=}2$ fluctuations arising from the proximity to Rokhsar-Kivelson (RK) point. For $0.4{\leq}V{<}0.6$, accessible system sizes appear to exit this RK critical region. In this regime the $B_1$ gap associated with the columnar order closes faster, while the $B_2$ gap associated with the plaquette order stays finite. This suggests a columnar order for $V{\lesssim }0.6$. For $V>0.6$, the two excitation gaps remain nearly indistinguishable and exhibit approximate \(L^{-2}\) scaling over the accessible system sizes, suggesting that these systems may still lie within the critical regime associated with the RK point.

In this work, we also present several concrete methodological advancements. We show that sufficiently expressive GCNNs with real parameters can represent arbitrary real-valued wavefunctions, including those with sign changes, in any nontrivial real one-dimensional irreps of the symmetry group. 
This contrasts with simpler NQS architectures, which, when parametrized by real parameters, can represent only positive wavefunctions. 
In the trivial sector, real-parameter GCNNs can represent arbitrary positive wavefunctions. 
This allows us to use GCNNs for reliable fnCTRQMC calculations by preventing phase ambiguities caused by phase fluctuations, while also reducing computational cost.
We also present extensions to general higher-dimensional irreps and irreps with complex characters. 
Additionally, we formulate and analyze fixed-node methods that can be used to estimate ground states of nontrivial symmetry sectors for discrete Hamiltonians. Lastly, we develop a foundation model approach to produce pretrained GCNNs that provide reliable estimates of ground states across a range of Hamiltonian parameters, thereby reducing the computational cost of the training calculations.

The remainder of this paper is organized as follows. In Sec.~\ref{sec:qdm}, we briefly introduce the square-lattice QDM and summarize the previous numerical results pertinent to the ground-state phase diagram of the problem. 
In Sec.~\ref{subsec:CTRQMC}, we describe the continuous-time reptation quantum Monte Carlo (CTRQMC) method employed in this work, 
followed by a discussion on the fixed-node approximation in Sec.~\ref{subsec:FN}, where we discuss and analyze the method when applied to study ground-state energies in nontrivial symmetry sectors. 
We discuss the implementation of CTRQMC in Sec.~\ref{subsec:implementation_ctrqmc}.
Section~\ref{sec:fmgcnn} introduces the foundation group convolutional neural network (FMGCNN) developed in this work to construct variational trial wavefunctions across different values of the Hamiltonian parameter. 
In Sec.~\ref{sec:GCNNReality}, we establish the representability of the required wavefunctions using GCNNs with real parameters. Section~\ref{sec:var_wf} then describes the construction of Jastrow variational wavefunctions for comparison. 
In Sec.~\ref{sec:results}, we present our numerical results for the ground-state energies and symmetry-resolved excitation gaps, and examine their finite-size scaling to investigate the phase structure of the model. Finally, in Sec.~\ref{sec:conclusion}, we present our conclusions.
\begin{table*}[t]
\caption{Previous numerical studies of the square-lattice QDM below RK point. $L$ is the largest linear system size used for the phase discrimination.\label{tab:qdm_previous}}
\centering
\begin{tabular*}{\textwidth}{@{\extracolsep{\fill}}llcl@{}}
\hline
Reference & Method & $L$ & Ground-states at $V<1$ \\
\hline
Sachdev~\cite{sachdev_ed}
  & ED & $6$
  & columnar up to the RK point \\
Leung \etal{}~\cite{leung_chiu_runge}
  & ED & 8
  & columnar for $V\lesssim-0.2$; plaquette for $-0.2\lesssim V<1$ \\
Sylju{\aa}sen~\cite{syljuasen_ctrqmc}
  & continuous-time reptation QMC & 32 %the phase structure was figured out using 32 only.
  & columnar for $V<0.60(5)$; plaquette for $0.60(5)<V<1$ \\
Ralko \etal{}~\cite{Ralko2008}
  & ED; Green's-function QMC & 22
  & columnar for $V\lesssim0.0(1)$; mixed for $0.0(1)\lesssim V<1$ \\
Banerjee \etal{}~\cite{banerjee_et_al}
  & Path-integral MC, ED in a dual height model & 24
  & columnar for all $V<1$ \\
Oakes \etal{}~\cite{oaeks_et_al}
  & biased classical trajectory sampling & 16
  & columnar for all $V<1$ \\
Yan \etal{}~\cite{yan_et_al}
  & finite temperature sweeping-cluster QMC  & 64
  & mixed over a wide range; columnar only as $V\to-\infty$ \\
Sharma \etal{}~\cite{OjasviGCNN1}
  & lattice symmetry covariant GCNN & 32
  & columnar for $V<0.4$; $0.4<V<1$ unresolved \\
\hline
\end{tabular*}
\end{table*}
\section{Quantum dimer model on the square lattice\label{sec:qdm}}
\begin{figure}
    \centering
    \includegraphics[width=0.95\columnwidth]{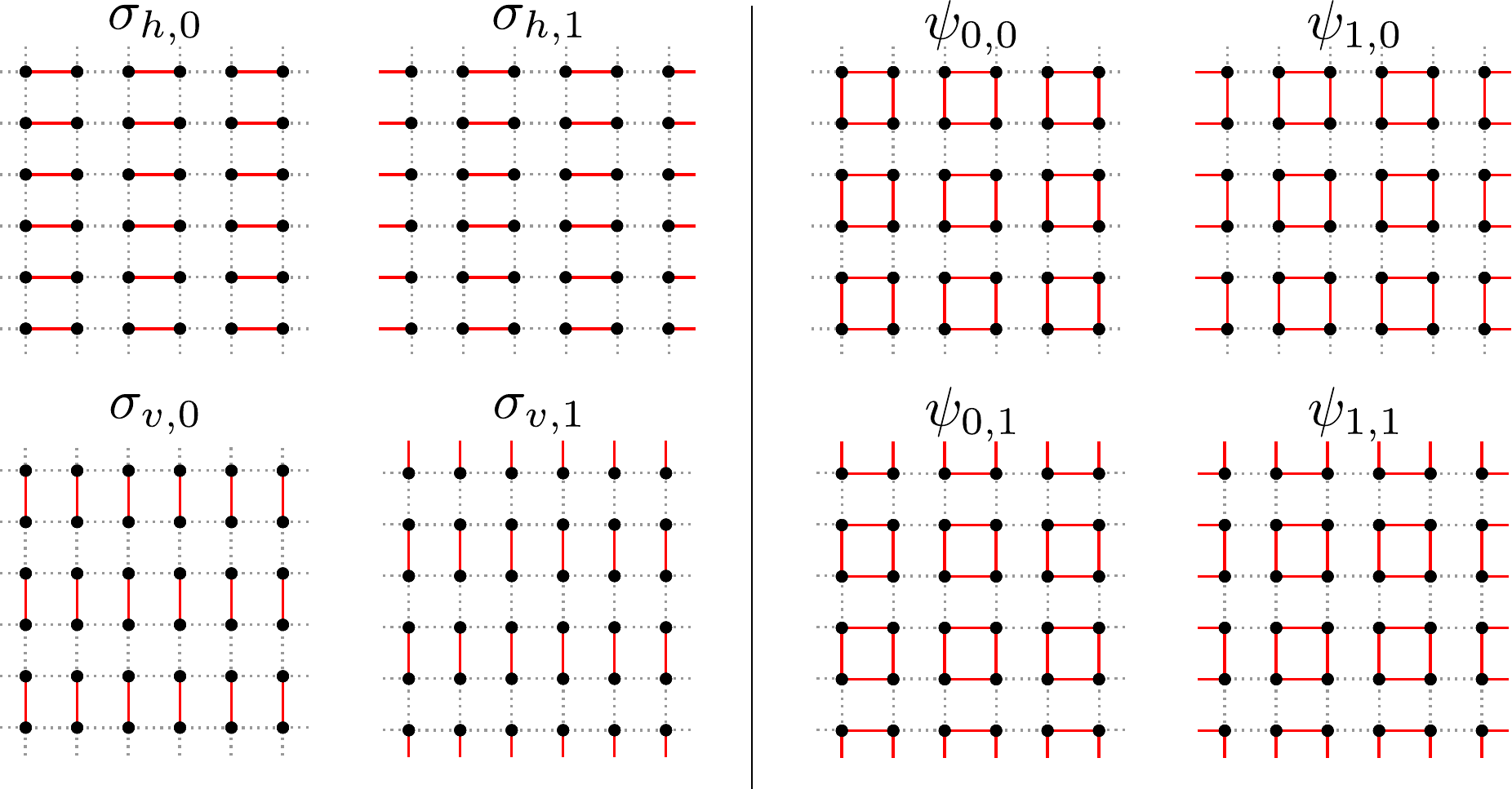}
    \caption{The four ideal columnar ordered states (left) and the four ideal plaquette states (right). The red squares on the right-hand side represent resonance between horizontal and vertical plaquettes.\label{fig:orderedPhases}}
\end{figure}
The square-lattice quantum dimer model~\cite{rokhsar_kivelson} is defined on the space of fully packed hard-core dimer coverings on a periodic $L\times L$ lattice such that distinct coverings form an orthonormal basis. The Hamiltonian of the system has the form
\begin{equation}
H{=}{-t\sum_{\scriptscriptstyle\rm plaq.}} \vert\rhombV\rangle\langle \rhombH\vert{+}\vert\rhombH\rangle\langle \rhombV\vert + {{V}\sum_{\scriptscriptstyle\rm  plaq.}} \vert\rhombV\rangle\langle \rhombV\vert{+}\vert\rhombH\rangle\langle \rhombH\vert 
\label{eq:qdm_hamiltonian}
\end{equation}
A plaquette is flippable when two dimers occupy a pair of opposite edges. The kinetic term in the Hamiltonian interchanges horizontal and vertical flippable plaquettes with matrix element $-t$. We set $t{=}1$ throughout. The potential term assigns an energy $V$ to each flippable plaquette. 
The QDM Hamiltonian conserves the two winding numbers $(w_x,w_y)$, associated with the oriented dimer fluxes across the two noncontractible cuts of the torus. The orientation of each dimer is defined from the $A$ sublattice to the $B$ sublattice of the square lattice. At the RK point, i.e., at $V{=}1$, the equal-amplitude superposition of all dimer coverings inside any winding sector is an exact zero-energy ground state. 
For large negative $V$, the potential term favours configurations with a large number of flippable plaquettes, leading to columnar order.
There are four symmetry-related columnar patterns and four plaquette-ordered patterns (Fig.~\ref{fig:orderedPhases}). 
We focus on the $V{<}1$ regime where at low energies it is sufficient to consider the zero-winding sector. The $V{<}1$ regime has competing columnar, plaquette, and mixed crystal phases which break distinct symmetries of the lattice.

\subsection{Competing orders and symmetry-resolved gaps \label{subsec:qdm_symmetry}}
The plaquette ordering is associated with an equal-weight linear superposition of horizontal and vertical flippable plaquettes on one-fourth of the plaquettes. The mixed phase is instead associated with an unequal-weight superposition. Determining which of these ordered phases persists as the RK point is approached has been the subject of several numerical studies. These orders can be distinguished by the symmetry quantum numbers of their ground states~\cite {Ralko2008,OjasviGCNN1}. 
On a finite lattice, the four symmetry-related columnar states span a space that decomposes into a direct sum of irreps  $A_1(k{=}0,0)\oplus B_1(k{=}0,0)\oplus p_{\rm long}$ of dimensions $1,1$ and $2$, respectively (see Ref.~\cite{OjasviGCNN1} for details). Three irreps corresponding to these form three distinct low energy eigenspaces in a finite system. The columnar ordered state shown in Fig.~\ref{fig:orderedPhases} is a superposition of the three irreps and can be realised as a ground state of the Hamiltonian if the three irreps become degenerate in the thermodynamic limit. 
On the other hand, the span of the four plaquette states decomposes into a direct sum of irreps $A_1(k{=}0,0)\oplus B_2(k{=}\pi,\pi)\oplus p_{\rm long}$. The plaquette states can be realised as the ground state if the three irreps become degenerate in the thermodynamic limit. The mixed phase arises if all these irreps are degenerate. 

To distinguish the phases, we track the following gaps
\begin{align}
  \Delta_{B_1}(L) &= E_{B_1}(0,0)-E_{A_1}(0,0), \nonumber\\
  \Delta_{B_2}(L) &= E_{B_2}(\pi,\pi)-E_{A_1}(0,0), 
\end{align}
where $E_\rho(k)$ is the ground-state energy of the states transforming with momentum $k$ and little group irrep $\rho$. 
In the thermodynamic limit, $\Delta_{B_1}$ vanishes for columnar order, whereas $\Delta_{B_2}$ vanishes for plaquette order. Both gaps vanish in the mixed phase. In our notation, the point-group operations are defined about a lattice site. 
$\Delta_{p_{\rm long}}$, the gap associated with two degenerate low energy states forming a 2D irrep at momenta $(0,\pi)$ and $(\pi,0)$, is found to collapse to 0 convincingly~\cite{Ralko2008,OjasviGCNN1}; however, this sector does not discriminate the three scenarios.
\subsection{Previous numerical results}
\label{subsec:qdm_previous}
Previous numerical studies agree on columnar order for sufficiently negative $V$, but different approaches and measures lead to different conclusions as $V$ approaches the RK point. Table~\ref{tab:qdm_previous} summarizes the methods, system sizes, and proposed phase structure. 

Early studies using exact diagonalization (ED) on small lattices of linear size up to $L=6$ showed evidence of a columnar phase~\cite{sachdev_ed} for $V<1$, while ED on a larger $L=8$ lattice ~\cite{leung_chiu_runge}  suggested the possibility of a plaquette phase in the region $V\in[-0.2,1]$. Using CTRQMC (similar to what we use in this work) on lattices up to $L=32$, Sylju{\aa}sen~\cite{syljuasen_ctrqmc} found that 
columnar order disappeared near $V_c=0.60(5)$ based on the columnar and nematic order parameter estimates and suggested a plaquette order between $V_c$ and the RK point.

Ralko \etal{}~\cite{Ralko2008} examined the same symmetry-resolved gaps considered here, using ED ($L=8$) and Green's-function Monte Carlo ($L\leq 22$). They extrapolated the gaps to the thermodynamic limit and inferred a columnar order for $V\lesssim0$, mixed phase for $0\lesssim V\lesssim 1.0$ and suggested a possible weak plaquette phase for $V\gtrsim0.6$. Using a sweeping-cluster stochastic series expansion technique at low but finite temperatures on lattices up to $L=64$, Yan \etal{}~\cite{yan_et_al} calculated probability distributions of columnar order parameter orientations which suggested a mixed phase over the entire range of $V<1$. 

Banerjee \etal{}~\cite{banerjee_et_al} used path-integral QMC but in dual height variables. Based on the  order parameter distributions on lattices up to $L=24$, they inferred columnar order throughout $V<1$. They, however, found interfaces between columnar domains to be of plaquette character. For $V\gtrsim-0.2$, they observed an approximate emergent $\mathrm{SO}(2)$ symmetry and a soft mode that makes finite-size calculations difficult. Oakes~\etal{}~\cite{oaeks_et_al} used a biased sampling of semi-classical trajectories through dimer configuration space to infer order parameter distributions and found columnar order throughout $V<1$, with plaquette and mixed order appearing as metastable states. A finite-temperature study using sweeping cluster algorithms augmented by winding number fluctuations showed results consistent with a high-temperature Coulomb gas that transitioned into a lower-temperature columnar phase~\cite{DabholkarSweepingCluster}.

In our previous work~\cite{OjasviGCNN1}, we used GCNNs to obtain the lowest variational energy in each symmetry sector on lattices up to $L=32$. The gaps favoured columnar order for $V<0.4$. For
$0.4<V<1$, the splittings were too small to distinguish the candidate orders reliably at the accuracy of the variational calculation. This motivated the present work to refine the individual sector energies by
imaginary-time projection using fnCTRQMC.

\section{Quantum Monte Carlo and Neural Network methods\label{sec:methods}}
\begin{figure}[t]
\includegraphics[width=0.9\columnwidth]{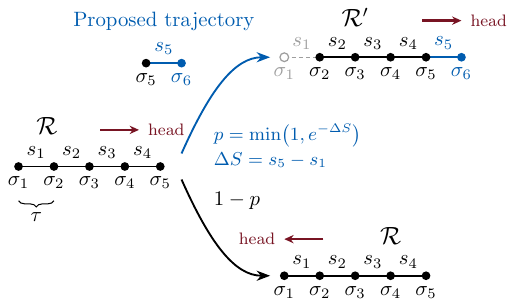}
\caption{Schematic illustration of a CTRQMC update for $N=5$. The reptile $\mathcal{R}=(\sigma_1,\dots,\sigma_5)$ consists of 4 segments of duration $\tau$ with $i$-th segment carrying a trajectory action $s_i$. The maroon arrow marks the head. A new segment $\sigma_5\to\sigma_6$ with action $s_5$ (blue) is generated from the head by the continuous-time Markov process. With probability $p=\min(1,e^{s_1-s_5})$, it is appended at the head, and the tail segment (grey) is discarded, resulting in the updated reptile $\mathcal{R}'=(\sigma_2,\dots,\sigma_6)$. Otherwise, with probability $1{-}p$, $\mathcal{R}$ is kept and its head is flipped to $\sigma_1$ (bounce algorithm).\label{fig:reptation_update}}
\end{figure}
In this section, we describe the numerical building blocks employed in our calculations. 
We first outline the CTRQMC method and discuss the role of symmetry quantum numbers of the guiding wavefunction.
We then discuss the fixed-node approximation, which allows us to extend CTRQMC to symmetry sectors affected by the sign problem, and discuss its applicability to symmetry-sector-specific ground-state calculations. 
Next, we describe our parallel implementation of the reptation algorithm on GPUs.
We then introduce the foundation-model GCNN architecture and the modifications adopted to reduce its computational cost. 
Finally, we describe the simpler variational wavefunctions used for comparison with the GCNN guiding wavefunctions.

\subsection{Continuous-time Reptation Quantum Monte Carlo (CTRQMC)\label{subsec:CTRQMC}}
The idea underlying CTRQMC~\cite{CarleoCTRQMC,BaroniRQMC, BeccaSorella2017} is to approximate the ground-state of a Hamiltonian $H$ by imaginary-time evolution by $e^{-\beta H}$ of a variational state $\ket{\psi_{v}}$. The total evolution time $\beta$ is divided into $N{-}1$ segments of durations $\tau{=}\beta/(N{-}1)$. The energy of the ground state can then be obtained as the large-$\beta$ limit of
\begin{equation*} 
    E_\beta{=}
    \frac{
    \displaystyle\sum_{\sigma_0, \sigma_1, \dots, \sigma_N}
        \psi_{v}(\sigma_0) 
        H_{\sigma_0, \sigma_1} \mathcal{G}^{\tau}_{\sigma_1, \sigma_2}
        \dots
        \mathcal{G}^{\tau}_{\sigma_{N{-}1}, \sigma_N}
        \psi_{v}(\sigma_N)
    }
    {
        \displaystyle\sum_{\sigma_1, \dots, \sigma_N}
        \psi_{v}(\sigma_1) \mathcal{G}^{\tau}_{\sigma_1, \sigma_2}
        \dots
        \mathcal{G}^{\tau}_{\sigma_{N{-}1}, \sigma_N}
        \psi_{v}(\sigma_N)
    },
\end{equation*}
where $\mathcal{G}^{\tau} {=} e^{-\tau H}$, and the sum runs over a state sequence ${\mathcal{R}}{=}\{\sigma_1, \dots, \sigma_{N} \}$ in classical dimer configuration space connected by $\mathcal{G}^{\tau}$, referred to as a \textit{reptile}. The energy $E_\beta$ can be estimated as the expectation value $\mathbb{E}_\mathcal{W}[E_{\rm est}]$ of 
\begin{equation}
E_{\rm est}({\mathcal{R}}){=}\frac{e_L(\sigma_1) + e_L(\sigma_N)}{2},\;e_L(\sigma){=}\frac{\langle \sigma | H | \psi_{v} \rangle}{\langle \sigma | \psi_{v} \rangle} \label{eq:elocEstimator}
\end{equation}
if the reptiles are sampled from a distribution
\begin{equation}
    \mathcal{W}({\mathcal{R}}) \propto \psi_{v}(\sigma_{1})\left[ \prod_{i=1}^{N-1} {{\mathcal{G}}}^{\tau}_{\sigma_{i}, \sigma_{i+1}} \right] \psi_{v}(\sigma_{N})\label{eq:desiredReptileDistribution}.
\end{equation}
This is a well-defined probability distribution when $\psi_v$ is positive and $H$ has non-positive off-diagonal elements. 

\paragraph*{Update rule:} For such $\psi_v$ and $H$, CTRQMC~\cite{CarleoCTRQMC,BaroniRQMC} prescribes a strategy to sample reptiles from $\mathcal{W}$ using a Markov chain on a space of weighted, directed reptiles $\boldsymbol{\mathcal{R}}=(\mathcal{R},\mathcal{S},d)$ where $\mathcal{S}=(s_1,s_2\dots,s_{N-1})$ associates a real-valued action to each segment (Fig.~\ref{fig:reptation_update}) and $d$ specifies the direction of reptation, thereby identifying one of the two ends as the head ($\sigma_{\rm head}{=}\sigma_N$ or $\sigma_1$). The update moves the reptile forward by one segment at a time.
In each move, the reptile samples a segment described by $[(\sigma_{\rm head},\sigma_{\tau}),s]$ and with a Metropolis acceptance probability, appends it at the head and sheds the segment at the tail. 
The direction of reptation is reversed whenever the proposed move is rejected.
The update is designed to satisfy (generalized) detailed balance (See Appendix~\ref{app:detailedBalance}) condition with respect to a distribution $\boldsymbol{\mathcal{W}}(\boldsymbol{\mathcal{R}})$ whose marginal distribution over $\mathcal{R}$ is $\mathcal{W}$.  
 
The proposal segment is picked as follows. First, a trajectory $\mathcal{T}$  with initial state $\sigma_{\rm head}$ and duration $\tau$ is sampled from a continuous-time Markov process (CTMP) defined by a transition rate:
\begin{equation}
r[\mu_1\to\mu_2]=\frac{\psi_{v}(\mu_2)}{\psi_{v}(\mu_1)} O_{\mu_1\mu_2}.\label{eq:ctrqmc_rates}
\end{equation}
where $O$ represents the off-diagonal part of $-H$ (We use $D$ for the diagonal part of $-H$).
Each sample trajectory $\mathcal{T}$ from the CTMP is a finite sequence $\sigma_{\rm head}{=}\mu_0{\to}\mu_1\to \mu_2{\dots}$ such that $\mu_i{\neq}\mu_{i-1}$ together with jump times $0{<}t_1{<}t_2{<}\dots{<}\tau$ where jumps from $\mu_{i-1}$ to $\mu_{i}$ occur at time $t_i$. The proposed segment is $[(\sigma_{\rm head},\mu_{\rm final}),s_{\mathcal{T}}]$ where the trajectory action is given by 
\begin{equation}
s_\mathcal{T}=\sum_{j=0}^{m}(t_{j+1}-t_j)e_L(\mu_j).
\label{eq:ctrqmc_action}
\end{equation}
where $m$ is the number of jumps in the sample, $t_0{=}0$ and $t_{m+1}{=}\tau$. The segment is accepted with probability $\min[1,\exp(s_{\rm tail}-s_{\mathcal{T}})]$. The Markov process over $\boldsymbol{\mathcal{R}}$ results in the desired steady state marginal distribution $\mathcal{W}$ (Eq.~\ref{eq:desiredReptileDistribution}) over reptiles $\mathcal{R}$ as shown in Appendix~\ref{app:detailedBalance}.

\paragraph*{CTRQMC applied to $\psi_v$ with quantum numbers:} In this work, we consider the case where CTRQMC is guided by $\psi_v$ that transforms under an irrep of the symmetry group $G$ different from the one in which the ground state lives. 
Since the steady-state energy estimate converges to $\langle e_L \rangle _{\mathcal{W}}={\langle \psi_v | H e^{-\beta H} | \psi_v \rangle}/{\langle \psi_v | e^{-\beta H} | \psi_v \rangle}$
and $H$ is invariant under $G$, $e^{-\beta H} | \psi_v \rangle$ transforms in the same irrep as $\psi_v$ and $\langle e_L \rangle _{\mathcal{W}}$ converges for large $\beta$ to the irrep specific ground-state. Unfortunately, this does not work as a CTRQMC strategy. Since $H$ is stoquastic (i.e., its off-diagonal matrix elements are non-positive), the ground state can be chosen to be non-negative (according to the Perron-Frobenius theorem) and must be in the $A_1 (k=0,0)$ sector. Consider $\psi_v$ in any other irrep. Due to orthogonality with the positive $A_1 (k=0,0)$  state, the wavefunction will need to have a negative real part somewhere. Such a $\psi_v$ cannot be used as a CTRQMC guiding wavefunction for the given $H$  as Eq.~\ref{eq:ctrqmc_rates} can then become negative (unless $H$ is reducible). In the next section we introduce the fixed-node method which modifies $H$ just enough to eliminate the anomalously signed rates. 

\subsection{Fixed-Node approximation\label{subsec:FN}}

\paragraph*{Fixed-node Hamiltonian:} To tackle the sign problem, we work with the lattice fixed-node approximation~\cite{PhysRevLett.72.2442, PhysRevB.86.075109, PhysRevB.51.13039, BeccaSorella2017}. 
We consider a real valued guiding function $\psi_v$ (assumed to be normalized for simplicity) which can change sign. For configurations $\sigma\neq\sigma'$ connected by $H$, let $s_{\sigma\sigma'}{=}\psi_{v}(\sigma)H_{\sigma\sigma'}\psi_{v}(\sigma')$; the problematic negative rates in Eq.~\ref{eq:ctrqmc_rates} correspond to $s_{\sigma\sigma'}{>}0$. Fixed-node approximation considers the Hamiltonian $H^{\rm fn}{=}P[H+(1+\gamma)K]P$ acting on the support of $\psi_v$ where $P$ projects onto the support of $\psi_v$ and 
\begin{align}
K_{\sigma\mu}=
\begin{cases}
V_{\rm sf}(\sigma), & \sigma=\mu,\\
-H_{\sigma\mu}, & s_{\sigma\mu}>0,\\
0, & \text{otherwise},
\end{cases}
\label{eq:fixed_node_correction}
\end{align}
where the sign-flip potential $V_{\rm sf}$ is given by
\begin{align}
V_{\rm sf}(\sigma)&=\sum_{\mu:\,s_{\sigma\mu}>0}H_{\sigma\mu}\frac{\psi_{v}(\mu)}{\psi_{v}(\sigma)}=t\sum_{\mu:\,s_{\sigma\mu}>0}\left|\frac{\psi_{v}(\mu)}{\psi_{v}(\sigma)}\right|.\label{eq:spinflipCorrection}
\end{align}
For any $\gamma{>}-1$, ground-state energy $E_{0}^{\rm fn}(\gamma)$ of $H^{\rm fn}$ is a variational upper bound on $E_0$ at least as good as the energy of the guiding variational wavefunction $E_v{=}\langle \psi_v |H| \psi_v \rangle$ as argued below. For $\gamma\geq0$, the sign problem is resolved, allowing CTRQMC to be performed to obtain a ground state, which lies in the same sector as $\psi_v$.

\paragraph*{$\gamma$-dependent variational bound:} At $\gamma{=}-1$, $H^{\rm fn}=PHP$, therefore $E^{\rm fn}(-1)$, which is the $H$-expectation value of a function with support inside the support of $\psi_v$, upper bounds $E_0$. The ground-state energy $E^{\rm fn}(\gamma)$ increases with $\gamma$ as $\partial_\gamma E^{\rm fn}=\langle K\rangle \geq 0$ (Hellmann-Feynman theorem); the quantity is non-negative as $K$ is positive-semidefinite:
\begin{equation}
\langle \psi |K| \psi \rangle = \frac{1}{2}\sum_{\sigma,\mu:s_{\sigma\mu}>0} s_{\sigma\mu}\left|\frac{\psi(\sigma)}{\psi_v(\sigma)} - \frac{\psi(\mu)}{\psi_v(\mu)}\right|^2\geq 0.\label{eq:positivity} 
\end{equation}
Since this vanishes for $\psi{=}\psi_v$, we have $\langle \psi_v |H^{\rm fn}| \psi_v \rangle{=}E_v$ for any $\gamma$. These properties, together with the variational principle, imply
\begin{equation}
E_v\geq E_0^{\rm fn}(\gamma) \geq E_0^{\rm fn}(-1)\geq E_0\text{ , for }\gamma>-1
\end{equation}
and thus $E^{\rm fn}_0(\gamma)$ is a variational upper bound on $E_0$ that is at least as good as the guiding-wavefunction's energy expectation $E_v$, and since $\partial_\gamma E^{\rm fn}_0 \geq 0$, the bound improves as $\gamma$ decreases. 
In the modified Hamiltonian, any matrix element $H_{\sigma\mu}$ having a sign-problem is replaced with $-\gamma H_{\sigma\mu}$ and therefore $H^{\rm fn}$ is sign-problem-free for any $\gamma{\geq}0$, with $\gamma{=}0$ yielding the best variational approximation suitable for CTRQMC.

Having summarized the fixed-node approximation, we discuss how the lattice symmetry considerations affect the fixed-node approximation. Techniques for symmetry constraints have been employed in continuum fixed-node approximations~\cite{PhysRevB.60.4558,PhysRevB.83.195118} but in discrete systems to our knowledge. In particular, we show that $H^{\rm fn}$ constructed using the guiding wavefunction $\psi_v$ is invariant under the lattice symmetry $G$ of $H$, provided $\psi_v$ transforms under a real 1D irrep of $G$. Secondly, we show that the ground state energy of $H^{\rm fn}$ for $\gamma\geq 0$ is a variational bound to the ground state energy for the sector with quantum numbers same as those of $\psi_v$. These allow us to use a fixed-node approach to improve the variational energy of the GCNN wavefunction in other symmetry sectors. Below, we show that this estimate is exact if the nodal structures are accurately learned by the GCNN.

\paragraph*{Symmetry of $H^{\rm fn}$:}
For a real 1D irrep of a finite group, the group elements $g$ are represented by $\rho(g)\in \{\pm 1\}$ inside the 1D representation.
Thus, $\psi_v(g\sigma){=}\rho(g)\psi_v(\sigma)$. Since $H$ is invariant under $G$, its matrix elements satisfy $H_{g\sigma,g\mu}=H_{\sigma\mu}$. Consequently,
\begin{equation}
s_{g\sigma,g\mu}=\psi_v(g\sigma)H_{g\sigma,g\mu}\psi_v(g\mu)=\rho(g)^2s_{\sigma\mu}=s_{\sigma\mu},
\end{equation}
i.e. the set of sign-flip pairs is invariant under the action of $G$. From these, it is straightforward to check that $K$ and $V_{\rm sf}$ defined in Eq.~\ref{eq:fixed_node_correction} and Eq.~\ref{eq:spinflipCorrection} are also invariant. The support of $\psi_v$ is invariant under $G$; hence, $P$ also preserves the symmetry. Therefore, $H^{\rm fn}$ is also invariant under $G$.
\begin{figure}
    \centering
    \includegraphics[width=1\columnwidth]{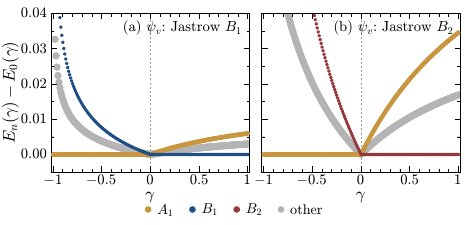}
    \caption{$\gamma$-dependence of the spectrum of $H^{\rm fn}$ (lowest eigenvalues shown relative to the corresponding ground state) for $(L, V){=}(6, 0.5)$. (a) Spectrum $H^{\rm fn}$ constructed from a Jastrow function $\psi_v$ in $B_1 (k{=}0,0)$ sector. (b) $H^{\rm fn}$ constructed from a Jastrow function in $B_2 (k{=}\pi,\pi)$ sector showing that a ground-state of $H^{\rm fn}$ is in the same sector as $\psi_v$ for all $\gamma\geq 0$.}
    \label{fig:gammaDependenceOfGlobalGroundState}
\end{figure}
\paragraph*{Ground-state of $H^{\rm fn}$  for $\gamma\geq 0$:} Though $H^{\rm fn}$ (for $\gamma>0$) is not stoquastic, it is similarity transformable to a stoquastic matrix by a diagonal involution $S_{\sigma\mu}={\rm sgn}(\psi_v(\sigma))\delta_{\sigma\mu}$ (for concreteness ${\rm sgn}(0)$ can be chosen to be $1$. Projection to the support of $\psi_v$ makes this inconsequential). $M=SH^{\rm fn}S^{-1}$ is $G$-invariant if $\psi_v$ transforms under a real 1D irrep $\rho(g)\in\{\pm 1\}$:
\begin{multline}
M_{g\sigma,g\mu}={\rm sgn}(\psi_v(g\sigma))H^{\rm fn}_{\sigma\mu}{\rm sgn}(\psi_v(g\mu))=M_{\sigma\mu}
\end{multline}
It has a ground-state $\bar \varphi$ which is non-negative. Its symmetrization 
\begin{equation}
\varphi(\sigma) = \sum_{g\in G}\bar \varphi(g\sigma)
\end{equation}
does not vanish and is non-negative, $G$-invariant eigenstate of $M$. Rotating back gives the ground-state $S\varphi$ of $H^{\rm fn}$. Under action of $G$, it transforms like $\psi_v$:
\begin{equation}
(S\varphi)(g\sigma)={\rm sgn}(\psi_v(g\sigma))\varphi(g\sigma)=\rho(g)(S\varphi)(\sigma)
\end{equation}
In Fig.~\ref{fig:gammaDependenceOfGlobalGroundState}, we illustrate this in the specific case of a small system where ED can be performed to get the ground states.
The summary is that $H^{\rm fn}$ (for $\gamma\geq 0$) has a ground state that transforms under $G$ like $\psi_v$, and the ground-state energy $E_\rho$ of $H$ in the symmetry sector of $\psi_v$ is upper-bounded by the fixed-node approximation.
\begin{equation}
E_{\rho} \leq E^{\rm fn}_0(\gamma) \leq E_v\text{ for }\gamma\geq 0.
\end{equation}

\begin{figure}
\includegraphics[width=\columnwidth]{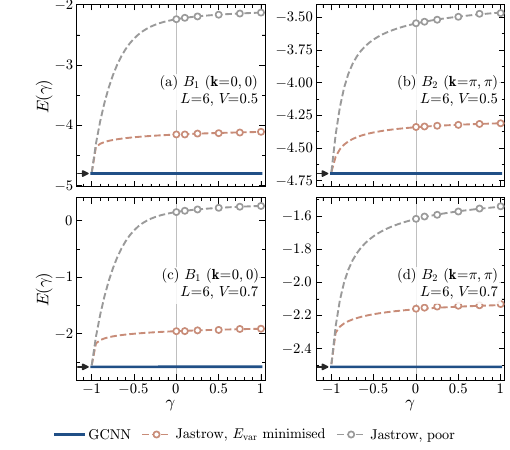}
  \caption{Ground-state energy of fixed-node Hamiltonian $E^{\rm fn}_0(\gamma)$ as a function of the parameter $\gamma$ for $L=6$. Lines show results from ED of $H^{\rm fn}$ built from an optimized GCNN (solid) and a Jastrow trial state (dashed) described in Sec.~\ref{sec:var_wf}. Orange and grey dashed lines show the cases where parameters were optimally picked (by minimizing variational energy) and randomly picked, respectively. Open circles are CT-RQMC fixed-node energies for the Jastrow trial states ($\beta{=}32$). The arrows mark the exact ground-state energy $E_{0}$  in the sector obtained by ED. Only $\gamma {\ge} 0$ can be sampled by CTRQMC. The GCNN fixed-node energy is within ${\sim}10^{-4}$ of $E_{\rm exact}$ for all $\gamma$, whereas the Jastrow states carry a large error. For $\gamma{>}0$, the ground-state of $H^{\rm fn}$ has the quantum numbers of $\psi_v$, for $\gamma{<}0$, the energy shown is the ground-state obtained after projecting $H^{\rm fn}$ to the symmetry sector of $\psi_v$
\label{fig:gammaDependence}}
\end{figure}
\paragraph*{FN approximation and accurate nodal regions in $\psi_v$:}
Fixed-node based CTRQMC (fnCTRQMC) converges to the correct ground-state energy if, across the nodes, the wavefunction ratios of $\psi_v$ match those of the true ground state. This is because the ground-state energy of $H^{\rm fn}(\gamma)$ is larger than $E_\rho$ (energy of the ground-state $\psi_0$ of $H$ in the symmetry sector of $\psi_v$) by an amount at the most (assuming $P=\mathbb{I}$) $(1+\gamma)\langle \psi_0 | K | \psi_0\rangle$:
\begin{equation}
E^{\rm fn}_0 \leq \langle \psi_0| H^{\rm fn} |\psi_0 \rangle \implies E^{\rm fn}_0- E_\rho \leq (1+\gamma)\langle \psi_0 | K | \psi_0\rangle \nonumber
\end{equation}
which vanishes (Eq.~\ref{eq:positivity}) if
\begin{equation}
\frac{\psi_{0}(\sigma)}{\psi_{v}(\sigma)}=\frac{\psi_{0}(\mu)}{\psi_{v}(\mu)}\text{ whenever }s_{\sigma\mu}>0. 
\end{equation}
Thus, the accuracy of the fixed-node approximation depends on both the accuracy of the node positions and the accuracy of amplitude ratios across the nodes. This is unlike continuum fixed-node methods. 
Weak $\gamma$ dependence of the ground-state energy $E^{\rm fn}(\gamma)$ suggests accurate nodal structures. In Fig.~\ref{fig:gammaDependence}, we show the ground-state energy of $H^{\rm fn}$ as a function of $\gamma$ for two different choices of the guiding wavefunction. 
One is a simple two-parameter variational wavefunction (see Sec.~\ref{sec:var_wf}) and the second is an optimized GCNN state. 
$H^{\rm fn}$ built using GCNN guiding function produces $E^{\rm fn}$ which is nearly $\gamma$-independent and matches the true ground-state nearly exactly. 
On the other hand, a poorly chosen variational wavefunction produces $H^{\rm fn}$ whose ground state is $\gamma$-dependent. With a simple parametrized wavefunction, even after optimization, the nodal structures do not come out correct. 
This results in poor CTRQMC estimates at $\gamma=0$ and associated strong $\gamma$ dependence. This shows the main advantage of the GCNN - namely, the ability to accurately capture the wavefunction structure across node-crossing pairs, rather than merely providing a low variational energy.

\subsection{Implementation of neural-network-guided fixed-node CTRQMC}
\label{subsec:implementation_ctrqmc}
In this subsection, we describe several implementation choices relevant to the computational efficiency, numerical stability, and reproducibility of neural-network-guided CTRQMC.

\paragraph*{Parallel reptiles:} 
We evolve $N_{\rm r}$ ($\sim64$ for larger systems and 512 for smaller ones) independent reptiles simultaneously on a GPU, vectorized using JAX~\cite{jax2018github}. Each reptile is initialized with a sample from $|\psi_v|^2$. We then grow each reptile by combining $N-1$ CTMP sample sequences (without the Metropolis filtering), each of duration $\tau=\beta/(N-1)$, but during this initialization phase the tail is not dropped. This initialization procedure does not produce reptiles sampled from Eq.~\ref{eq:desiredReptileDistribution}, and therefore requires thermalization using Monte Carlo update dynamics described in Sec~\ref{subsec:CTRQMC}. CTMP sampling is performed for each reptile using the standard Gillespie algorithm, implemented in a vectorized manner.

Starting from the head $\sigma$ of each reptile, calculation of the rates (Eq.~\ref{eq:ctrqmc_rates}), $e_L$ (Eq.~\ref{eq:elocEstimator}) and trajectory action (Eq.~\ref{eq:ctrqmc_action}) involves evaluation of the GCNN wavefunction $\psi_v(\mu)$ for every $\mu$ connected to the head $\sigma$ by the Hamiltonian. Every such estimation for rates, $e_L$ or $s$ requires $L^2/2$ wavefunction evaluations (maximum number of flippable plaquettes in a configuration). Overall, each elementary jump step requires $N_rL^2/2$ GCNN evaluations, which are efficiently performed using the GPU. For a typical head configuration, especially closer to the RK point, the number of flippable plaquettes is much less than $L^2/2$. The cost can be reduced significantly (by up to $30$\% in clock time) by using multi-dispatch versions, which can handle evaluations of fewer than $L^2/2$ connected elements. 

\begin{figure*}[ht]
\includegraphics[width=0.9\textwidth]{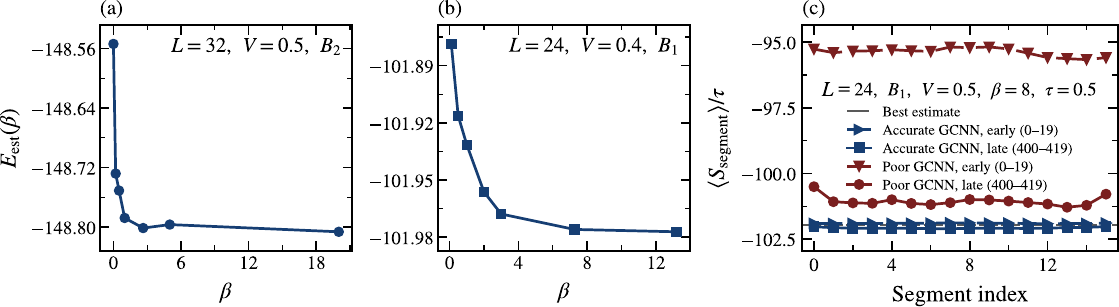}
\caption{(a,b): Convergence of CTRQMC with the projection time $\beta$. Energy estimate $E_{\rm est}$ as a function of the projection time $\beta$ for (a) the $B_2$ sector at $L=32$, $V=0.5$ and (b) the $B_1$ sector at $L=24$, $V=0.4$; the value at $\beta=0$ is the variational energy of the trial state. (c) Averaged trajectory action in different segments in a reptile, $\langle S_{\rm segment}\rangle/\tau$, as a function of the segment index for the $B_1$ sector at $L=24$, $V=0.5$, $\beta=8$, and $\tau=0.5$. For an accurate (blue lines) and a poorly converged (maroon lines) GCNN trial state, averaged over the first ($0$-$19$) and later ($400$-$419$) reptation steps. The dashed line is the true ground state energy. For a good guiding function, the trajectory action is nearly constant, resulting in a high acceptance rate and low autocorrelations.}
\label{fig:betaDependence}
\end{figure*}

\paragraph*{Other details: }
All calculations using GCNN guided fnCTRQMC presented in the results section were performed with  $N_r{=}256$ or $512$ for $L{\leq} 24$ and $\tau{=}0.5$ and $N{=}41$ (equivalent to $\beta{=}20$). For $L{=}32$, $N_r{=}64$ reptiles were used. 
We used $\gamma=0$ for most calculations, however it occasionally results in reptiles getting trapped in bad sign-pockets and producing anomalously high errorbars and energy estimates. We found it beneficial to use $\gamma=0.05$ in such cases. For $L{=}32$, the RQMC calculation involved approximately $2 \times 10^4$ iterations and required about four days on an $A100$ GPU. The computational time was considerably shorter for smaller system sizes. Statistical uncertainties were estimated using the Flyvbjerg-Petersen blocking method applied to the time series of energy estimates averaged over the $N_r$ independent reptiles~\cite{flyvbjerg1989error}.

\paragraph*{Benefit of using accurate variational wavefunctions: }In addition to accurately capturing the nodal structures, the accuracy of the GCNN wavefunction is helpful in two other ways. Firstly the low energy expectation implies that the amplitude of the wavefunction in higher energy states is low, which mildly reduces the projection time $\beta$ required~(Fig.~\ref{fig:betaDependence}). More importantly the Metropolis acceptance rates ${\min}\{1,\exp(s_{\rm tail}-s_{\rm new})\}$ can be very low if $s_{\rm new}$ varies widely. This is the case for a poor guiding function. For a well-trained GCNN, the trajectory action $s_{\rm new}$ values are nearly constant, independent of the trajectory. This yields a high acceptance rate even for large $\tau$, resulting in low autocorrelations [Fig.~\ref{fig:betaDependence}(c)]. These allow us to obtain excellent estimates with moderate number of iterations ($\sim 10^4$). 

\subsection{Foundation-model GCNN\label{sec:fmgcnn}}
GCNNs incorporate lattice symmetries into the NN architecture through equivariant transformations~\cite{pmlr-v48-cohenc16, roth2021groupconvolutionalneuralnetworks}.
In our previous work~\cite{OjasviGCNN1}, we constructed a GCNN that accommodates local degrees of freedom transforming non-trivially under lattice symmetries, which allowed us to construct wavefunctions for QDM in different symmetry sectors with the network output projected onto a specified irrep of the lattice symmetry group, all while respecting the transformation properties of the local dimer variables. 
To study the ground states over a range of $V$, we extend this architecture by incorporating $V$ as an additional input to the network. 
This allows a single network to represent a family of variational wavefunctions across different values of $V$ (separate networks for $A_1, B_1$ and $B_2$ sectors), rather than requiring an independently trained network at each $V$, which in turn reduces the cost of training the networks for each $V$.
We refer to this architecture as the foundation-model GCNN (FMGCNN).
Since accuracy is paramount, the pretrained FMGCNN states are subsequently trained further for only a few hundred iterations at the target $V$ values before using them for the fnCTRQMC calculations.
\paragraph*{Input encoding and embedding layer:}
The FMGCNN takes as input the augmented configuration $\tilde{\sigma}=(\sigma;V)$, 
where the encoding of the dimer configurations $\sigma$ as flattened arrays in $\{1,2,3,4\}^{\otimes L^2}$, and the manifestation of the group action on the input states are identical to the ones presented in our previous work~\cite{OjasviGCNN1}.
A symmetry operation $g\in G=\rm p4m$ acts on the dimer configuration by permuting the sites and relabeling the dimer orientations; we denote the map on the dimer configurations as $g\sigma$. It leaves the scalar interaction strength $V$ unchanged.
The action on the augmented input is therefore
\begin{equation}
    \tilde{\rho}(g)\,\tilde{\sigma}=\bigl(g\sigma;\,V\bigr),
    \label{eq:aug_rep}
\end{equation}
which satisfies $\tilde{\rho}(g_1)\tilde{\rho}(g_2)=\tilde{\rho}(g_1g_2)$. 
The first layer, viz. the embedding layer of the FMGCNN, maps $\tilde{\sigma}$ to a feature map $\boldsymbol{\text{f}}^1$ over $G$,
\begin{equation}
    \boldsymbol{\text{f}}_g^{1,\alpha} = \text{SELU} \left[ \sum_{\vec{r}\in \mathbb{L}} (g^{-1}\sigma)_{\vec{r}} K^{\alpha}_{\vec{r}} + VK_V^{\alpha}+ b^{1,\alpha}\right],\quad g\in {G},
    \label{eq:embedding}
\end{equation}
where $K$ and $K_V$ are the embedding kernels that act on the dimer configuration and on $V$, respectively, $b$ is the bias, SELU is the complex scaled exponential linear unit~\cite{OjasviGCNN1}, and $\alpha{=}1,{\dots},c_1$ is the channel index, which we suppress hereafter. The first term aggregates the local dimer degrees of freedom, while the second term injects the interaction strength ($V$) into every feature. Since $V$ is invariant under $g$, the term $VK_V^{\alpha}$ is the same for every $g$ and acts as an additional $g$-independent bias. The embedding layer, therefore, has the same equivariance as in the original GCNN~\cite{roth2021groupconvolutionalneuralnetworks}: $\boldsymbol{\text{f}}^1_g(\tilde{\rho}(u)\tilde{\sigma})=\boldsymbol{\text{f}}^1_{u^{-1}g}(\tilde{\sigma}) \; \forall u\in G$. 
Although the size of the input layer here has increased by one, the subsequent layers continue to have features of size $|G|$ ($=8L^2$ for $\rm p4m$) in each channel.

\paragraph*{Subsequent layers and implementation details:}
The output of the embedding layer is further passed to $(\mathcal{L}{-}1)$ group-convolutional (GC) layers ($\mathcal{L}$ being the number of layers in the network), which transform one feature map over $G$ into another,
\begin{equation}
\label{eq:gconv_layer}
    \boldsymbol{\text{f}}_g^{\,i+1} = {\rm GC}[ \boldsymbol{\text{f}}^{\,i}]_g\coloneq \text{SELU} \left[ \sum_{h \in G} W_{h^{-1}g}^{i+1} \boldsymbol{\text{f}}_h^{\,i} + b^{i+1}\right].
\end{equation}
Here $W,b$ are the GC kernels and biases, respectively. All the layers of the FMGCNN satisfy the equivariance property.
Finally, the features at the $\mathcal{L}{\text{th}}$ layer are added and projected onto an irrep of $G$ as
\begin{equation}
\psi_\theta(\sigma,V) = \sum_{g\in G} \chi_{g}^* \sum_{k=1}^{c_{\mathcal{L}}}  \exp\, \boldsymbol{\text{f}}^{\,\mathcal{L},k}_{g} ,\label{eq:project_on_irreps}
\end{equation}
where $\chi_{g}$, $\theta$ and $c_{\mathcal{L}}$ are the characters, network parameters, and number of channels in the $\mathcal{L}^{\text{th}}$ layer, respectively. 
Here we employ a two-layer FMGCNN with $(4,2)$ channels for $L{\leq} 24$. The loss function used for optimization is $\sum_{V\in\mathcal V} E_v (\theta,V)$, where $E_v(\theta,V)$ is the energy expectation value of $H(V)$ for the state $\psi_\theta(\cdot,V)$. The set $ \mathcal V$ of about 100 $V$ values is chosen uniformly randomly from $[0.4,1.0]$. 
The dimer configurations used during FMGCNN training are sampled using Monte Carlo updates. In our previous work~\cite{OjasviGCNN1}, we employed the directed-loop (or worm) algorithm for sampling dimer configurations. However, since worm updates do not parallelise efficiently on GPUs, our GPU implementation initially uses local plaquette-flip updates for a few iterations before switching to the directed-loop algorithm. This allows us to exploit GPU parallelism during the initial updates while retaining the directed-loop algorithm for subsequent sampling.
For each symmetry sector, we first train the FMGCNN, then fine-tune it for each value of $V$ (for better accuracy) before performing fnCTRQMC. Extending the training procedure to larger systems becomes computationally demanding, which is why we restricted training our FMGCNN to system sizes up to $L{=}24$. 

\paragraph*{Accuracy of FMGCNN:}
The FMGCNN is trained over a range of $V$ values, allowing a single network to represent the ground states across different $V$s in each symmetry sector. 
We find that it provides an excellent pre-trained starting point for further optimization at specific values of $V$.
\begin{figure}[ht]{
    \includegraphics[width=\columnwidth]{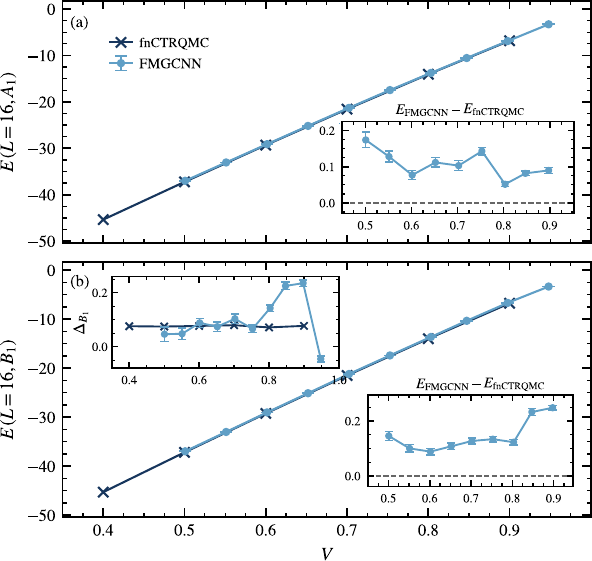}
    \caption{Comparison of the ground-state energies obtained using FMGCNN (trained over the range $0.4{\leq} V{\leq} 1$) and fnCTRQMC for $L{=}16$ as a function of $V$ in the (a) $A_1$ and (b) $B_1$ symmetry sectors. The bottom insets in (a) and (b) show the energy difference between the FMGCNN and CTRQMC results, $E_{\rm FMGCNN}-E_{\rm fnCTRQMC}$ in the $A_1$ and $B_1$ sectors, respectively. The upper inset in (b) shows the $B_1$ excitation gap, $\Delta_{B_1}$, obtained using both methods.}
    \label{fig:fmgcnn_comparison}}
\end{figure}
%from which further training can be done to refine the network for specific $V$ values. 
In this section, we demonstrate the ability of the FMGCNN to accurately capture the ground-state energies in the $A_1$ and $B_1$ symmetry sectors. For this purpose, we compare the energies obtained in these sectors 
from FMGCNN trained over $0.4 \leq V \leq 1.0$ with those obtained using 
fnCTRQMC, which we use as a proxy for the true ground state energies. 
Figure~\ref{fig:fmgcnn_comparison}(a) and Fig.~\ref{fig:fmgcnn_comparison}(b) show this comparison for $L=16$ in the $A_1$ and $B_1$ sector, respectively.
The foundation model reproduces the overall dependence of the ground-state energies on $V$ reasonably well in both symmetry sectors, although some deviations from the fnCTRQMC results remain (bottom insets in both figures), at most $0.2$ above the true ground state. The upper inset in Fig.~\ref{fig:fmgcnn_comparison}(b) compares the $B_1$ excitation gaps, $\Delta_{B_1}$, calculated using the two approaches as a function of $V$. 
We use FMGCNN for $L\leq 24$ whereas for $L{=}32$, we use separately trained GCNNs at individual values of $V$, since an extensive analysis of $V$ dependence at this system size was not part of our initial plan. 

\subsection{Covariant functions representable using purely real valued GCNNs\label{sec:GCNNReality}}
NNs construct accurate wavefunctions by approximating the log of the wavefunction, which is then exponentiated. If parameters of the network are real, the NN produces real outputs whose exponential is real and positive, whereas complex parameters produce complex outputs whose exponential is complex. Constructing a wavefunction that is real but can change sign is therefore not easy. A natural approach is to use complex parametrization and enlarge the domain to the entire complex plane. Upon training, the complex parameters may adjust such that the wavefunction phase is $0$ or $\pi$ (modulo a global phase). In practice, even a well-trained NQS has phases that wind between $0$ and $\pi$ rather than produce discrete jumps at the node. The fixed-node approximation on the other hand (as we described in Sec.~\ref{subsec:FN}) works for real-valued functions on which $\rm sgn$ function is well-defined. Thus, NQS guiding wavefunctions without a real projection are not ideally suited for fixed-node methods. 

In this section, we first point out that thanks to the signs of the characters in the final projection step (Eq.~\ref{eq:project_on_irreps}) GCNNs can produce wavefunctions that can change signs by using real parameters. More importantly, we point out that arbitrary positive wavefunctions that transform under $(A_1,k=0,0)$ and arbitrary real functions that transform under $(B_1,k=0,0)$ and $B_2(k=\pi,\pi)$ can be represented with a real-parameter GCNN. This crucially allows GCNNs to be used for our fnCTRQMC calculations. 

\paragraph*{Positive functions in $A_1 (k{=}0,0)$ sector:} In the trivial representation, characters $\chi(g){=}1$ for all $g{\in} G$. From Eq.~\ref{eq:project_on_irreps}, the wavefunction can be negative only if the NN is complex, i.e., the parameters need to be complex. Thus, in this sector, wavefunctions that change sign cannot be encoded as a GCNN with real parameters. In our case, the Hamiltonian $H$ has non-positive off-diagonal elements and the $A_1 (k{=}0,0)$ state of our interest is positive. Therefore, it is representable as a GCNN.

\paragraph*{Real function in nontrivial irreps with real characters:} Consider any nontrivial irrep with real characters and let $\psi$ be a real state in it. It can be written as the projection of an equivariant function
\begin{equation}
\psi(\sigma) =  \sum_g \chi_g F_g(\sigma)\label{eq:GroupProjectionGeneral}
\end{equation}
where $F$ is equivariant: $F_{ug}(\sigma) = F_g(u^{-1}\sigma)$. Let $C$ be less than the minimum of $F$. Redefine $F$ as $F-C$, such that it is strictly positive. Equation~\ref{eq:GroupProjectionGeneral} still holds true as $\sum_g \chi_g=0$ on account of orthogonality with the characters of the trivial irrep. The function mapping $\sigma$ to $\ln F_g(\sigma)\in \mathbb{R}$ in the final layer is equivariant and is therefore representable using a real parameter GCNN of sufficient expressivity. This result allows us to reliably implement the calculations for the $A_1, B_1$ and $B_2$ energies presented in this work.

\paragraph*{Arbitrary function in irreps with non-real characters:} The above construction can be extended straightforwardly to show that any function - real or complex - transforming covariantly in an irrep with complex character can be represented using a real-parameter-GCNN. 

\subsection{Jastrow variational wavefunctions for comparison\label{sec:var_wf}}
\begin{figure}
    \centering
    \includegraphics[width=0.9\columnwidth]{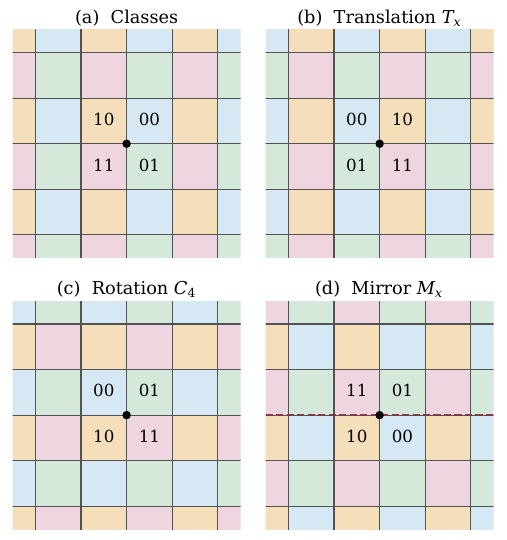}
    \caption{Action of lattice symmetries on the plaquette sublattice classes used in the construction of the $B_1$ and $B_2$ variational states. Panel (a) shows the reference labelling. Panels (b)-(d) show how the labels move under unit translation along $x$, counterclockwise rotation by $\pi/2$ about the marked site, and reflection across the horizontal line through that site.}
    \label{fig:plaquetteClasses}
\end{figure}
We compare the results from CTRQMC based on the GCNN guiding wavefunctions with those obtained using a variational wavefunction with the right symmetries. Variational wavefunctions are constructed such that they transform under the desired irrep $A_1(k=0,0)$, $B_1(k=0,0)$ or $B_2(k=\pi,\pi)$ and depend on the spatial arrangement of the flippable plaquettes. 
We first write the $A_1$ Jastrow variational wavefunction~\cite{syljuasen_ctrqmc} which can be expressed in terms of the number of flippable plaquettes $N_f$ and the number of adjacent flippable plaquettes with a shared dimer $N_{\rm pair}$:
\begin{equation}
\psi_{A_1} = \exp(\alpha_1 N_f + \alpha_2 N_{\rm pair})
\end{equation}
where the variational parameters $\alpha_i$ are optimized by minimizing the energy expectation value of $\psi_{A_1}$ within the $(0,0)$ winding sector. 
A simpler wavefunction that depended only on $N_f$ was found to have poor convergence.

To construct the remaining two wavefunctions which transform non-trivially under $G={\rm p4m}$, we define properties of configurations that are invariant under the kernel of the homomorphism from $G$ to the irrep under consideration. 

We associate with each plaquette one of four possible sublattice labels 
\begin{equation}
pq=(x\bmod 2)(y\bmod 2)\in \{00,01,10,11\}\nonumber
\end{equation}
where $(x,y)$ is the site lower-left of the plaquette (Fig.~\ref{fig:plaquetteClasses}). For a dimer covering $\sigma$, define $N_{h_0}(\sigma)$ as the number of flippable plaquettes with horizontal dimers on sublattices $\{00,01\}$, and $N_{h_1}$ counts those on $\{10,11\}$. Similarly, $N_{v_0}$ and $N_{v_1}$ count flippable plaquettes with vertical dimers on $\{00,10\}$ and $\{01,11\}$, respectively. 

We now see how these four observables transform when $\sigma$ is transformed by a lattice symmetry. A unit translation along $x$ interchanges the two horizontal counts and preserves each vertical count. A unit translation along $y$ interchanges the vertical counts and preserves each horizontal count.  A counterclockwise $\pi/2$ rotation about the lattice site at the origin cycles the classes as
$h_0\to v_0\to h_1\to v_1\to h_0$. Reflection across the horizontal axis interchanges $v_0$ and $v_1$ and preserves each horizontal class,
while reflection across $y=x$ exchanges $h_p$ and $v_p$. For each label $a\in \{h_0,h_1,v_0,v_1\}$, define
\begin{equation}
J_a(\sigma)=\exp\!\left[\alpha N_a(\sigma)+\alpha' N_{\bar a}(\sigma)\right],\label{eq:JastrowCorrelator}
\end{equation}
where $N_{\bar a}(\sigma)$ counts the total number of flippable plaquettes in the other three sublattice classes and $\alpha,\alpha'$ are variational parameters. The weights 
$J_a$ transform in the same way as $N_a$ under the lattice symmetries. The guiding amplitude
\begin{equation}
  \psi_{B_1}(\sigma)
  = (J_{h_0}(\sigma)+J_{h_1}(\sigma))-(J_{v_0}(\sigma)+J_{v_1}(\sigma))
\end{equation}
is invariant under translations and axial reflections and changes sign under $\pi/2$ rotations and diagonal reflections. It therefore transforms in the $B_1$ irrep at momentum $k=(0,0)$. The individual brackets contain functions that are invariant under the kernel of the homomorphism from the group to the $(B_1, k=0,0)$ irrep.

For the $B_2$ guiding state, we define $N_{pq}(\sigma)$ which counts all flippable plaquettes on sublattice $pq$, including both dimer orientations. A unit translation along $x$ carries sublattice $pq$ to $\bar p q$, while a unit translation along $y$ carries it to $p\bar q$. A counterclockwise $\pi/2$ rotation about the lattice site at the origin sends $pq$ to $\bar q p$. Reflection across the horizontal axis sends $pq$ to $p\bar q$, and reflection across $y=x$ sends it to $qp$. The corresponding weights $J_{pq}$ (defined analogously to Eq.~\ref{eq:JastrowCorrelator}) inherit these transformation properties. We use the guiding amplitude 
\begin{equation}
  \psi_{B_2}(\sigma)
  = (J_{00}(\sigma)+J_{11}(\sigma))-(J_{10}(\sigma)+J_{01}(\sigma)).
\end{equation}
A unit translation along either axis flips the sign of the amplitude, giving momentum $k=(\pi,\pi)$. Site-centred unit rotations and axial reflections also flip the sign, while diagonal reflections preserve it. The guiding state therefore transforms in the $B_2$ irrep at $k=(\pi,\pi)$. 
\section{Results\label{sec:results}}
We now present benchmarks and results of our GCNN-guided fnCTRQMC studies. 
We first discuss the results in the trivial $A_1$ symmetry sector, which contains the global ground state. 
Since this sector is sign-problem-free, we can also use a simpler Jastrow variational wavefunction as a guiding wavefunction for CTRQMC to get accurate results, providing an independent benchmark for our calculations. 
Using the results obtained, we also present an analysis of the system size and $V$ dependence of the ground-state energies and perform consistency checks based on the Hellmann-Feynman theorem.
We then study the case of nontrivial symmetry sectors, where the sign problem arises, and the use of NQS variational wavefunctions becomes advantageous. We show that GCNN-guided fnCTRQMC, despite being variational, yields energies and gaps that accurately match those obtained in previous studies using non-variational methods~\cite{Ralko2008}. We then present the main result of our study, in which we show the $V$ and $L$ dependence of the gaps in various symmetry sectors.
\begin{figure}[ht]{
    \includegraphics[width=\columnwidth]{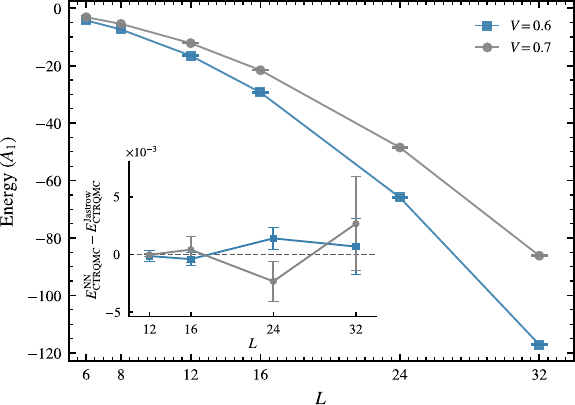}
    \caption{Ground-state energies in the trivial sector as a function of $L$ for $V{=}0.6$ and $ 0.7$. 
    The inset shows the difference between the energies obtained using NN-CTRQMC and Jastrow-CTRQMC, as a function of $L$. The small differences indicate the consistency of the energies obtained using the two trial wavefunctions.}
    \label{fig:jastrowNNcomparison}}
\end{figure}

\begin{figure}
    \centering
    \includegraphics[width=\columnwidth]{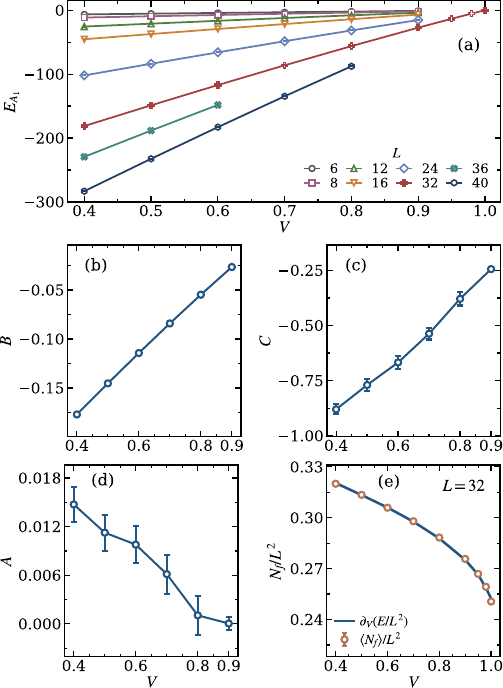}
    \caption{(a) Global ground state energy vs $V$ for all $L$ values that we calculated using CTRQMC. For $L\leq 32$, GCNN-guided CTRQMC and Jastrow-guided calculations were indistinguishable. Panels (b), (c), and (d) show $B$, $C$, and $A$, respectively, from fits of the energy to $E(L){=}A{+}BL^2{+}C/L$ at each $V$, using sizes $L{\geq}12$. Panel (e) compares the measured flippable plaquette density $\langle N_f\rangle/L^2$ at $L{=}32$ with $\partial_V(E/L^2)$ estimated from local quadratic fits.\label{fig:A1_V_L_dependence}}
\end{figure}
\subsection{Global ground state: comparison with Jastrow functions\label{sec:JastrowA1comparison}}

Fig.~\ref{fig:jastrowNNcomparison} shows the comparison between the energies in the $(A_1, k{=}0,0)$ sector, which is also the global ground state energy, obtained using CTRQMC calculations based on Jastrow variational wavefunction (defined in Sec.~\ref{sec:var_wf}) and the GCNN wavefunctions in systems up to $L{=}32$. 
In all cases, the two methods agree within error bars (inset shows the difference).
The GCNN-guided CTRQMC used $8\times 10^3$ iterations (with $\beta=20$), whereas the Jastrow-guided CTRQMC ($\beta=40$) used approximately $10^8$ iterations to achieve comparable error bars. 
Although the latter required more iterations, it had a comparable runtime because evaluating the Jastrow wavefunction on CPUs is substantially less expensive.
Thus, for the $A_1$ sector calculations considered here, the GCNN wavefunction offers no significant advantage over the simpler Jastrow wavefunction.
However, this agreement helps validate and provide a useful consistency check for our CTRQMC implementation.
We present the results for $V=0.6$ and $0.7$; the behaviour is qualitatively similar at the other values of $V$ considered.

\subsection{Global ground state: $L$ and $V$ dependence\label{sec:A1Ldependence}}
Here we analyse the dependence of the global ground-state energy on $L$ and $V$, using the CTRQMC calculations described in Sec.~\ref{sec:JastrowA1comparison}. 
For $L{\leq} 32$, both methods (Jastrow-guided and GCNN-guided) yield identical energies within error bars, while the results for $L{=}36, 40$ were obtained using Jastrow-guided CTRQMC only.
\begin{figure*}[ht]
	\centering
\includegraphics[width=0.85\textwidth]{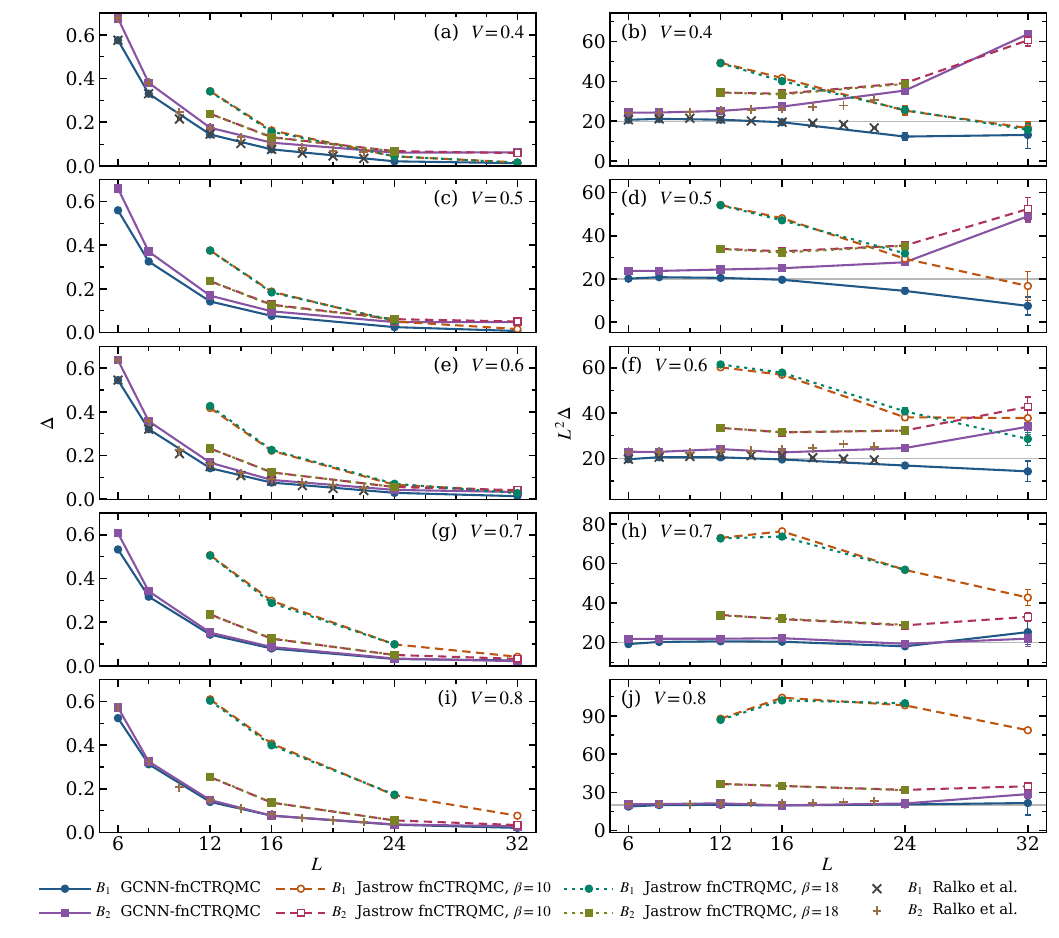}
	\caption{Summary of all the excitation gaps $\Delta$ calculated for the $B_1$ and $B_2$ symmetry sectors for $V=0.4,\,0.5,\,0.6,\,0.7,$ and $0.8$. The left column shows the excitation gaps calculated as functions of $L$, while the right column shows the rescaled gaps $L^2\Delta_{B_1}$ and $L^2\Delta_{B_2}$. Horizontal gray line shows $L^2\Delta=20$. Results are shown for system sizes $L=6,8,12,16,24,$ and $32$. Continuous lines show results obtained from GCNN-guided fnCTRQMC. Dashed and dotted lines show results from fnCTRQMC using Jastrow functions at $\beta=10$ and $\beta=18$ respectively. Disconnected markers show data from Ralko et al.~\cite{Ralko2008}. The latter matches the GCNN fnCTRQMC to high precision. Data for the gaps are given in Appendix~\ref{app:Tables}.\label{fig:gaps}}
\end{figure*}
Figure~\ref{fig:A1_V_L_dependence}(a) shows the global ground-state energies obtained from our calculations. 
For $L{\leq} 32$, the GCNN- and Jastrow-guided CTRQMC calculations yield energies that agree within error bars. Energies for $L{>}32$ were obtained using only Jastrow-guided methods. 
The energies are negative and increase monotonically with $V$, exhibiting a concave functional dependence on $V$ and approaching $E{=}0$ at $V{=}1$ for every $L$ at the RK point, which is expected. 
At all values of $V$ for which data is available at multiple system sizes, the energies are well described by the empirical form 
\begin{equation}
E(V,L)=A(V)+B(V)L^2+ \frac{C(V)}{L}
\end{equation}
where $B$ can be interpreted as the energy density and $C$ quantifies the subleading corrections; there is no linear term in $L$, which is likely due to the absence of open boundaries. The energy density $B$ [Fig.~\ref{fig:A1_V_L_dependence}(b)] is negative and increases almost linearly with $V$; its magnitude approaches $0$ as $V$ approaches 1. 
The coefficient $C$, which quantifies the correction $C/L$, exhibits a similar behaviour [Fig.~\ref{fig:A1_V_L_dependence}(c)]. 
For the range of systems considered we find a small, positive $L$-independent shift $A$ [Fig.~\ref{fig:A1_V_L_dependence}(d)], which also vanishes as the RK point is approached. 
Figure~\ref{fig:A1_V_L_dependence}(e) shows the derivative of energy density with respect to V, which, by Hellmann-Feynman theorem, should equal the flippable plaquette density, $N_{f}/L^2$. 
The derivatives shown here were calculated using the energy densities at $L{=}32$, rather than from $B$. We compare these derivatives with the flippable plaquette density estimated from GCNN-guided CTRQMC calculation. The diagonal observable, $N_f$, was estimated by averaging measurements over the middle segment of the CTRQMC reptile. The agreement between the two provides an additional benchmark of the methods. 

\subsection{Excitation gaps in the $B_1$ and $B_2$ sectors\label{sec:Gaps}}
This section presents the main results obtained using the methods developed in this work. 
The fnCTRQMC estimates provide a variational upper bound to the corresponding energies. 
However, the method becomes exact if the guiding wavefunction reproduces the exact wavefunction ratios across sign-changing configuration pairs as discussed in Sec.~\ref{subsec:FN}. 
Given the expressive power of the GCNN variational wavefunction, we expect it to accurately capture the nodal structures. 
This was demonstrated in small finite systems in Fig.~\ref{fig:gammaDependence}. 

Figure~\ref{fig:gaps} shows the excitation gaps $\Delta_{B_1}$ and $\Delta_{B_2}$ obtained using GCNN-guided fnCTRQMC along with estimates made using other methods. 
The right panels show $L^2\Delta$ based on the values from the left panels. 
We also present the gaps estimated in Ref.~\cite{Ralko2008}. where the gaps were estimated using exponential fits to unequal (imaginary) time correlations in the global ground state (trivial sector) for operators that transform under $(B_1 k{=}0,0)$ and $(B_2 k{=}\pi,\pi)$ irreps. 
These estimates are made using Green's function QMC in the sign-problem-free wavefunction and are therefore not variational. 
Despite being obtained using a variational fixed-node approximation, the GCNN-guided fnCTRRQMC results agree closely with these estimates; the deviation is minimal even after rescaling by $L^2$ in the right panel. 

We also show the results obtained using CTRQMC with simpler Jastrow guiding wavefunctions described in Sec.~\ref{sec:var_wf} which provide a much weaker upper bound on the energy especially at smaller system sizes where node-crossing events are more frequent due to smaller configuration space sizes. 
The Jastrow wavefunctions used here have two variational parameters $\alpha$ and $\alpha'$, which are optimized to minimize their variational energy. 
Since their initial variational energies are larger, we perform CTRQMC at $\beta=10$ and $\beta=18$ and find no significant change in their gap estimates, suggesting that the higher energy estimates are not attributable to insufficient projection length. 
In contrast, similar Jastrow wavefunctions in the $A_1$ sector produced results indistinguishable, within error bars, from those obtained using GCNN-guided CTRQMC.  
As seen in Figs.~\ref{fig:gaps}(a) and (b), the Jastrow-guided estimates improve with increasing system size and as $V$ moves farther from the RK point, approaching the GCNN-guided fnCTRQMC results. 
On the other hand, for smaller systems and for $V$ closer to the RK point [Figs.~\ref{fig:gaps}(i) and (j)] the Jastrow wavefunctions appear to produce poor estimates. 
This may suggest emergence of simpler correlations corresponding to an ordered phase setting in larger systems when $V$ is smaller [Figs.~\ref{fig:gaps}(a) and (b)]. 
The improvement in the estimates from Jastrow wavefunctions as $L$ increases is consistent with decreased importance of node crossing regions (quantified by sign flip fractions defined in Appendix~\ref{app:complexWF}) as $L$ increases. 
\begin{figure}
    \centering
    \includegraphics[width=1\columnwidth]{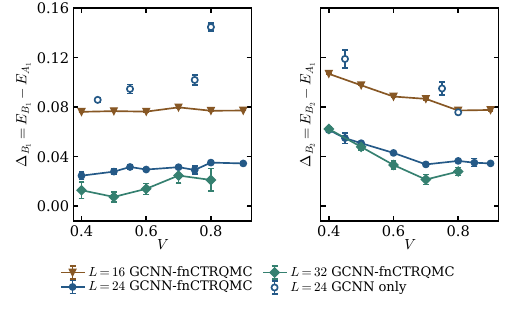}
    \caption{Gaps as a function of $V$ in the $B_1$ (left) and $B_2$ (right) sectors. Filled symbols connected by solid lines show GCNN-fnCTRQMC estimates for $L=16,24,32$. Open circles show the $L=24$ gaps obtained using variational GCNN estimates without CTRQMC of the excited-state energies to convey the improvement achieved using fn-CTRQMC.\label{fig:energyGapsVsV}}
\end{figure}

For all values of $V$ considered, we find that both gaps decay with $L$, as $\sim 20/L^2$, for smaller systems. 
This is evident in the right panels of Fig.~\ref{fig:gaps}, where the rescaled gaps approach the horizontal reference line $L^2\Delta=20$ at small $L$. 
For $V$ closer to the RK point, this is true for all values of $L$ we could study. 
At $V=0.4$, however, the gaps deviate from this trend; $\Delta_{B_2}$ saturates to a constant at large $L$ while $\Delta_{B_1}$ decays faster than $20/L^2$ at large $L$ [Fig.~\ref{fig:gaps}(a)]. 
This suggests a columnar ordered phase as discussed in Sec.~\ref{sec:qdm}. 
A similar trend is seen at $V=0.5$ and even at $V=0.6$. 
For $V>0.6$, the two gaps remain nearly indistinguishable to the largest system sizes accessible. Fig.~\ref{fig:energyGapsVsV} provides a complementary view of these results, showing the excitation gaps as a function of $V$ for different system sizes. For $V<0.6$, $\Delta_{B_2}$ increases while $\Delta_{B_1}$ decreases when $V$ decreases. Moreover, for $V<0.6$, $\Delta_{B_2}$ gaps saturate (as a function of $L$). For $V>0.6$, both gaps decrease with $L$.
Lastly, Fig.~\ref{fig:energyGapsVsV} also shows the excitation gaps at $L=24$ obtained directly from GCNN wavefunctions, without CTRQMC projection, for the representative values of $V$.
The gaps are calculated relative to global ground-state energy obtained from CTRQMC, which has a small statistical uncertainty. Consequently, the relative large gap estimates and their error bars arise primarily from $B_1$ and $B_2$ energy estimates.  
At each $V$ value, the CTRQMC projection improves (lowers) the energy estimates by approximately $0.03$-$0.2$. 
We find no systematic dependence of this improvement on V, as the variational estimates are sensitive to the point at which the training runs are terminated. 

In principle, the GCNN-guided fnCTRQMC methods are variational and the gaps presented here are upper bounds ($A_1$ energies are accurate). Assuming the observed decay of the $B_1$ variational gap with $L$ for $V\gtrsim 0.6$ persists asymptotically this will rule out the possibility of pure plaquette phase irrespective of the variational bias. However, comparison of our gap estimates against non-variational methods indicates that the results show negligible variational bias. The observed saturation of the $B_2$ gap at $V=0.4,0.5$ suggests a columnar order in $V<0.6$ regime consistent with the inference in Ref.~\cite{syljuasen_ctrqmc}. 
Although saturation is not yet visible at $L\leq 32$, a clear gap between $B_1$ and $B_2$ energies (the latter being higher) persists at $V=0.6$ possibly indicating a columnar phase here as well. 
For $V>0.6$, the results are less conclusive. 
While the simultaneous closing of the two gaps could indicate a mixed phase, their similar magnitudes and approximate $L^{-2}$ scaling are also consistent with the accessible system sizes remaining within the finite-size critical regime associated with the RK point. Distinguishing these possibilities requires calculations on larger lattices. 
%=========================================================================
\section{Conclusion\label{sec:conclusion}}
In this work, we developed methods to use GCNNs as guiding wavefunctions for fixed-node CTRQMC calculations on discrete Hamiltonians, producing high-precision ground-state energy estimates in nontrivial symmetry sectors distinct from the global ground state. 
In the process of developing the techniques, we established that GCNNs with real parameters (of sufficient expressivity) can represent (i) arbitrary positive wavefunctions in the trivial irrep, (ii) arbitrary real wavefunctions in any nontrivial irrep with real characters, and (iii) arbitrary complex wavefunctions in irreps with complex characters. 
Real-parameter GCNNs are sufficient to represent arbitrary wavefunctions within the nontrivial symmetry sectors of interest. 
Avoiding complex parameters helps us construct wavefunctions with no phase ambiguities and whose amplitudes have a well-defined sign. 

Additionally, we formulated and analysed the fixed-node approximation for discrete Hamiltonians (QDM),
extending its application to the calculation of lowest energies in one-dimensional symmetry sectors distinct from the global ground state sector.
As in the general fixed-node method, an accurate description of the nodes and of the wavefunction ratios between connected configurations with opposite signs is required to obtain a tight variational upper bound. 
We believe that the large number of easily trainable parameters available to the GCNN (in contrast to simpler Jastrow wavefunctions) allows GCNNs to accurately learn node properties and thus produce accurate results in fnCTRQMC calculations. 
In addition to presenting the general strategies, we implement these methods in a challenging problem, namely that of the phase diagram of the QDM to the left of the RK point and validate our claim by showing that the GCNN-guided fnCTRQMC method can indeed produce energy estimates identical to non-variational methods. We find that simpler Jastrow-type guiding wavefunctions, in contrast to GCNNs, yield poorer variational bounds with fnCTRQMC.

Our analysis of the QDM produces accurate estimates of excitation gaps across different low-energy symmetry sectors at larger system sizes than those previously studied.  
The excitation gaps obtained using GCNN-guided fnCTRQMC agree closely with the estimates from Ralko et al.~\cite{Ralko2008}, which were obtained from imaginary-time correlation functions, over the range of system sizes ($L\leq 22$) and interaction strengths ($0.4\leq V\leq 0.9$), for which we have compared our results. 
Extending these calculations to $L=32$, we find that both $\Delta_{B_1}$ and $\Delta_{B_2}$ exhibit an approximate $20/L^2$ scaling at small system sizes throughout the values of $V$ studied. 
For $V\leq0.5$, the two gaps exhibit different behavior at larger system sizes. While $\Delta_{B_1}$ decreases faster than $L^{-2}$, $\Delta_{B_2}$ appears to saturate to a finite value, providing strong evidence for columnar order. 
A similar trend is observed at $V=0.6$. These observations are consistent with the extent of the columnar phase reported by Sylju{\aa}sen~\cite{syljuasen_ctrqmc}, who estimated a transition from columnar to plaquette order at $V=0.60(5)$.

For $V>0.6$, however, we find no clear evidence for plaquette order. The two gaps remain nearly indistinguishable and exhibit an approximate $L^{-2}$ scaling up to the largest system sizes investigated. 
While the simultaneous closing of the two gaps would be consistent with a mixed phase, the presence of a nearly $V$-independent $20/L^2$ scaling for both gaps, identical to the behavior in the immediate vicinity of the RK point, suggests that the accessible system sizes may still lie within the RK critical regime. 
Our results therefore leave open the possibility that the apparent change in behavior for $V\gtrsim 0.6$ is a finite-size crossover associated with the proximity to the RK point.

The calculations reported here were performed primarily on V100 and A30 GPUs, with a small subset carried out on A100 GPUs. With access to state-of-the-art computing hardware, we expect the techniques presented here to extend straightforwardly to larger systems with minimal further refinement.
However, several directions can be pursued to further refine the methods. 
We used $(4,2)$ channels for the results presented in this work. 
Networks for larger systems of sizes up to $L{=}44$ could be trained with comparable resource usage; however, the fnCTRQMC calculations slow down during network inference. 
A limited set of experiments in systems up to $L{=}32$ indicates that smaller networks with $(3,1)$ channels suffice to yield equally good fnCTRQMC results. 
A careful analysis of the network complexity required for accurate results could help extend the calculations in larger systems. 
More generally applicable improvements include the use of strides and weight transfer. Strides defined by subgroups $H$ of $G$ can reduce the sizes of hidden layers, as the subsequent layers carry features parametrized by cosets $G/H$ whose cardinality is less than $|G|$~\cite{pmlr-v48-cohenc16}. Optimal subgroup choices may reveal interesting connections to the system's physics and reduce computing costs. Transferring weights from smaller systems to larger ones can also be a useful way to reduce computational cost by providing better initial states for studies of larger systems. 

\begin{acknowledgments}
GJS thanks Prashant Rao, S. Powell, F. Alet, O. Sylju{\aa}sen, and K. Damle for valuable discussions and inputs relevant to this work. We acknowledge the use of NetKet~\cite{vicentini_netket_2022, carleo_netket_2019} in performing the numerical calculations presented in this work. We thank the National Supercomputing Mission for providing computing resources of ``PARAM Brahma'' at IISER Pune, implemented by C-DAC and supported by the Ministry of Electronics and Information Technology (MeitY) and the Department of Science and Technology (DST), Government of India. We acknowledge the usage of the GPU cluster ‘fortytwo’ at IISER Pune. OS acknowledges financial support from the Council of Scientific and Industrial Research (CSIR), India, in the form of Senior Research Fellowship 09/0936(19331)/2024-EMR-I.
\end{acknowledgments}

\clearpage

\appendix
\section{Continuous-time reptation quantum Monte Carlo (CTRQMC)}
Here we provide additional details of the CTRQMC calculations presented in the main text. We first discuss the detailed balance condition and the steady-state distribution of the reptation algorithm. 
We then provide further analysis of the ground-state energy in the $A_1$ symmetry sector, followed by details of the finite-size scaling analysis of the symmetry-resolved excitation gaps.
\subsection{Detailed balance and steady state\label{app:detailedBalance}}  
In this section we sketch the argument to show that the update steps described in Sec.~\ref{subsec:CTRQMC} result in the desired steady state distribution $\mathcal{W}(\mathcal{R})$. 

\paragraph*{Exit rate:} The continuous-time Markov process (CTMP) with the rate shown in Eq.~\ref{eq:ctrqmc_rates} results in an exit rate given by 
\begin{equation}
R_\mu=\sum_{\nu} \frac{\psi_{v}(\nu)}{\psi_{v}(\mu)} O_{\mu\nu} = -D_{\mu} - e_L(\mu)
\end{equation}
where the right-hand side follows from the definition of $D$, $O$ ($D,O$ are the diagonal and off-diagonal parts of $-H$) and $e_L$ (Eq.~\ref{eq:elocEstimator}). The negative coefficient of the kinetic term in Eq.~\ref{eq:qdm_hamiltonian} and positive $\psi_v$ guarantees that $r$ (Eq.~\ref{eq:ctrqmc_rates}) and $R$ are non negative.

\paragraph*{Probability of a proposed segment:}  The normalized probability density associated with a CTMP sample trajectory $\mathcal{T}$ with jumps appearing at times $t_1,t_2\dots t_m$ between the states in the sequence $\sigma_{\rm head}=\mu_0,\mu_1,\dots \mu_{m-1},\mu_m$ is 
\begin{equation}
q(\mathcal{T}|\mu_0)=\frac{\psi_{{\rm v}}\left(\mu_{m}\right)}{\psi_{{\rm v}}\left(\mu_0\right)}e^{-\sum_{j=0}^{m}R_{\mu_{j}}(t_{j+1}-t_{j})}\prod_{j=0}^{m-1}O_{\mu_{j}\mu_{j+1}}.
\label{eq:CTMPProbDist}
\end{equation}
where $t_{m+1}=\tau$ and $t_0=0$. Based on the update rule described in Sec.~\ref{subsec:CTRQMC}, a segment $[(\sigma,\mu),s]$ connecting the head $\sigma$ to the state $\mu$ with a trajectory action $s$ is likely to be proposed with probability
\begin{equation}
p([(\sigma,\nu),s])=\int_{\mathcal{T}} q(\mathcal{T}|\sigma)\delta(s_{\mathcal{T}}-s)\label{eq:segmentProposalProbability}
\end{equation}
where $\int_\mathcal{T}$ represents the sum over the number of jumps, possible intermediate states and integrals over intervals such that the initial and final states are $\sigma$ and $\nu$, respectively:
\begin{equation}
\int_\mathcal{T} \equiv \sum_{m=0}^\infty  \int_{t_1=0}^{\tau} \dots \int_{t_m=t_{m-1}}^{\tau} \sum_{\mu_0}\sum_{\mu_1}\dots \sum_{\mu_{m}}\delta_{\mu_0\sigma}\delta_{\mu_m\nu}
\end{equation}
The proposal distribution is normalized $\sum_\nu \int_{-\infty}^{\infty} ds p = 1 $ on account of normalization of $q$.
\paragraph*{Probability of a time-reversed segment:} 
Now consider a time reversed process $\mathcal{T}_{\rm rev}$ where the state sequence is $\nu=\mu_m,\mu_{m-1}\dots \mu_1,\mu_0=\sigma$ where the jumps happen at times $\tau-t_i$ ($1\leq i\leq m $). An expression analogous to Eq.~\ref{eq:segmentProposalProbability} is obtained, but the $q$ is modified on account of the interchange of the initial and final configurations (First term of Eq.~\ref{eq:CTMPProbDist}). The trajectory action remains the same after the reversal. Comparing the forward and reversed trajectories between the end points, we get 
\begin{equation}
p([(\sigma,\mu),s]) = \frac{\psi_{v}(\mu)^2}{\psi_{v}(\sigma)^2} p([(\mu,\sigma),s])\label{eq:timeReversal}
\end{equation}

\paragraph*{Steady state:} After incorporating the Metropolis filtering of the proposed trajectories, the probability of a transition from $\boldsymbol{\mathcal{R}}$ with $\mathcal{R}=(\sigma_1,\sigma_2\dots \sigma_N)$ to $\boldsymbol{\mathcal{R}}'$ with $\mathcal{R}'=(\sigma_2\dots \sigma_{N+1})$ is 
\begin{equation}
T_{\boldsymbol{\mathcal{R}}\boldsymbol{\mathcal{R}}'}=\min(1,e^{s_{1}-s_{N}})p([(\sigma_N,\sigma_{N+1}),s_N]).
\end{equation}
Consider the time-reversed process from $\boldsymbol{\mathcal{R}}_-'$ to $\boldsymbol{\mathcal{R}}_-$, where the subscript indicates that the head direction is flipped. The transition probability is 
\begin{equation}
T_{\boldsymbol{\mathcal{R}}'_{-}\boldsymbol{\mathcal{R}}_{-}}=\min(1,e^{s_{N}-s_{1}})\frac{\psi_{v}(\sigma_1)^2}{\psi_{v}(\sigma_2)^2}p([(\sigma_1,\sigma_2),s_1]).
\end{equation}
Considering the balance between the forward and backward processes, the steady state of the  weighted reptiles can be written as 
\begin{equation}
{\boldsymbol{\mathcal{W}}}(\boldsymbol{\mathcal{R}})\propto\psi_{{\rm v}}(\sigma_{1})^{2}\prod_{i=1}^{N-1}p([(\sigma_{i},\sigma_{i+1}),s_{i}])e^{-s_{i}}\label{eq:TrueSteadyState}
\end{equation}
That this is the steady state can be inferred by noting that it satisfies
\begin{align}
{\boldsymbol{\mathcal{W}}}(\boldsymbol{\mathcal{R}})T_{\boldsymbol{\mathcal{R}}\boldsymbol{\mathcal{R}}'}&= {\boldsymbol{\mathcal{W}}}(\boldsymbol{\mathcal{R}}_{-}')T_{\boldsymbol{\mathcal{R}}'_{-}\boldsymbol{\mathcal{R}}_{-}}\\
\boldsymbol{\mathcal{W}}(\boldsymbol{\mathcal{R}})&=\boldsymbol{\mathcal{W}}(\boldsymbol{\mathcal{R}_-}).
\end{align}
The transition probabilities satisfy
\begin{equation}
T_{\boldsymbol{\mathcal{R}}\boldsymbol{\mathcal{R}}_{-}}+\sum_{\boldsymbol{\mathcal{R}}'} T_{\boldsymbol{\mathcal{R}}\boldsymbol{\mathcal{R}}'} = 1 
\end{equation}
These imply the steady state condition 
\[\boldsymbol{\mathcal W}(\boldsymbol{\mathcal R}_-)=\sum_{\boldsymbol{\mathcal R}'}\mathcal W(\boldsymbol{\mathcal R}'_-)T_{\boldsymbol{\mathcal R}'_-\boldsymbol{\mathcal R}-}+\mathcal W(\boldsymbol{\mathcal R})T_{\boldsymbol{\mathcal R}\boldsymbol{\mathcal R}_-}.\]
Steady state, which we assume is unique, is given by Eq.~\ref{eq:TrueSteadyState}. 
%%%%%%%%%%%%%%%%%%%%%%%%%%%%%%%%%%%%%%%%%%%%%%%%%%%%%%%%%%%%%%%%%%%%%%%%%%%%%%%%

\begin{table*}[h!]
\centering
\small
\setlength{\tabcolsep}{4pt}
\caption{$A_1$ energies for the available system sizes and couplings. For $V=0.95,0.98$ the calculations were performed at $\beta\sim 200$. The $L=6,8$ energies are from exact diagonalization.}
\label{tab:a1energy}
\begin{tabular}{rrrrrrr}
\hline\hline
$L$ & $V=0.40$ & $V=0.50$ & $V=0.60$ & $V=0.70$ & $V=0.80$ & $V=0.90$ \\ \hline
6 & $-6.510260$ & $-5.355153$ & $-4.223798$ & $-3.118349$ & $-2.041940$ & $-0.999541$ \\
8 & $-11.426789$ & $-9.388351$ & $-7.393911$ & $-5.447862$ & $-3.556838$ & $-1.732401$ \\
12 & $-25.55235(13)$ & $-20.98254(39)$ & $-16.51338(49)$ & $-12.15525(14)$ & $-7.92443(61)$ & $-3.848179(69)$ \\
16 & $-45.36261(33)$ & $-37.24556(22)$ & $-29.30804(55)$ & $-21.56909(75)$ & $-14.05556(61)$ & $-6.82029(13)$ \\
24 & $-101.99663(99)$ & $-83.73886(85)$ & $-65.88832(56)$ & $-48.48264(52)$ & $-31.58978(45)$ & $-15.32151(29)$ \\
32 & $-181.30103(98)$ & $-148.84688(90)$ & $-117.1148(24)$ & $-86.17275(76)$ & $-56.14383(42)$ & $-27.22780(20)$ \\
36 & $-229.4527(37)$ & $-188.3800(80)$ & $-148.2180(20)$ & --- & --- & --- \\
40 & $-283.2741(27)$ & $-232.5650(30)$ & $-182.9806(12)$ & $-134.6383(17)$ & $-87.7163(15)$ & --- \\
\hline\hline
\end{tabular}
\par\smallskip
\begin{tabular}{rrr}
\hline\hline
$L$ & $V=0.95$ & $V=0.98$ \\ \hline
32 & $-13.32326(17)$ & $-5.233196(51)$ \\
\hline\hline
\end{tabular}
\end{table*}

\begin{table*}[h!]
\centering
\small
\setlength{\tabcolsep}{4pt}
\caption{Excitation gaps $\Delta_{B_1}=E_{B_1}-E_{A_1}$ for the available system sizes and couplings. The $L=6,8$ gaps are from exact diagonalization and the larger-system gaps from GCNN-fnCTRQMC.}
\label{tab:b1gap}
\begin{tabular}{rrrrrrr}
\hline\hline
$L$ & $V=0.40$ & $V=0.50$ & $V=0.60$ & $V=0.70$ & $V=0.80$ & $V=0.90$ \\ \hline
6 & $0.575893$ & $0.559995$ & $0.545457$ & $0.533184$ & $0.523771$ & $0.517407$ \\
8 & $0.330971$ & $0.325504$ & $0.320913$ & $0.316985$ & $0.312588$ & $0.304800$ \\
12 & $0.14430(16)$ & $0.14258(41)$ & $0.14230(50)$ & $0.14311(28)$ & $0.14006(62)$ & $0.13218(22)$ \\
16 & $0.07615(37)$ & $0.07672(31)$ & $0.07632(59)$ & $0.07975(77)$ & $0.07702(76)$ & $0.07720(14)$ \\
24 & $0.0246(29)$ & $0.0252(21)$ & $0.0293(16)$ & $0.0314(17)$ & $0.03557(49)$ & $0.03459(30)$ \\
32 & $0.0128(66)$ & $0.0074(41)$ & $0.0140(44)$ & $0.0247(61)$ & $0.0211(91)$ & --- \\
\hline\hline
\end{tabular}
\end{table*}

\begin{table*}[t]
\centering
\small
\setlength{\tabcolsep}{4pt}
\caption{Excitation gaps $\Delta_{B_2}=E_{B_2}-E_{A_1}$ for the available system sizes and couplings. The $L=6,8$ gaps are from exact diagonalization and the larger-system gaps from GCNN-fnCTRQMC.}
\label{tab:b2gap}
\begin{tabular}{rrrrrrr}
\hline\hline
$L$ & $V=0.40$ & $V=0.50$ & $V=0.60$ & $V=0.70$ & $V=0.80$ & $V=0.90$ \\ \hline
6 & $0.675992$ & $0.659889$ & $0.637117$ & $0.607517$ & $0.572390$ & $0.534445$ \\
8 & $0.380911$ & $0.370831$ & $0.357591$ & $0.341838$ & $0.324899$ & $0.307675$ \\
12 & $0.17495(17)$ & $0.16926(43)$ & $0.16748(59)$ & $0.15214(22)$ & $0.14845(61)$ & $0.13920(13)$ \\
16 & $0.10685(45)$ & $0.09759(31)$ & $0.08849(63)$ & $0.08661(79)$ & $0.07723(68)$ & $0.07766(77)$ \\
24 & $0.0615(11)$ & $0.0482(13)$ & $0.0427(11)$ & $0.0336(15)$ & $0.03693(45)$ & $0.03461(30)$ \\
32 & $0.0623(16)$ & $0.0478(26)$ & $0.0332(34)$ & $0.0214(40)$ & $0.0279(32)$ & --- \\
\hline\hline
\end{tabular}
\end{table*}

%%%%%%%%%%%%%%%%%%%%%%%%%%%%%%%%%%%%%%%%%%%%%%%%%%%%%%%%%%%%%%%%%%%%%%%%%%%%%%%%%
\paragraph*{Marginal distribution over reptiles:} 
The marginal distribution over the reptiles $\mathcal{R}$ is obtained by ignoring i.e integrating out $s_i$ from the distribution over $\boldsymbol{\mathcal{R}}$. To perform this integral, we see that
\begin{equation}
\int p([(\sigma,\nu),s])e^{-s} ds = \int_\mathcal{T} q(\mathcal{T} | \sigma) e^{-s_\mathcal{T}}
\end{equation}
The right-hand side can be written as 
\begin{equation}
\frac{\psi_{{\rm v}}\left(\nu\right)}{\psi_{{\rm v}}\left(\sigma\right)}\int_{\mathcal{T}}e^{\sum_{j=0}^{m}D_{\mu_{j}}(t_{j+1}-t_{j})}\prod_{j=0}^{m-1}O_{\mu_{j}\mu_{j+1}}\label{eq:ToDyson}
\end{equation}
using $D=-R-e_L$ and Eq.~\ref{eq:CTMPProbDist}. The integral in the expression above can be identified as the Dyson expansion of the propagator. It can be written as the matrix element between $\mu_0=\sigma$ and $\mu_m=\nu$ of 
\begin{multline}
\sum_{m=0}^{\infty}\int_{0<t_{1}<t_{2}\dots t_{m}<\tau}dt_{1}\dots dt_{m}\\
\,e^{(\tau-t_{m})D}Oe^{(t_{m}-t_{m-1})D}O\cdots Oe^{(t_{1}-t_0)D}\\
=e^{D\tau}\sum_{m=0}^{\infty}\frac{1}{m!}\int  \mathfrak{T} \prod_{i=1}^m  O_{I}(t_i) dt_i=\mathcal{G}^\tau\nonumber
\end{multline}
where $\mathfrak{T}$ is the time ordering symbol and $O_I\equiv e^{-tD}Oe^{tD}$ is the interaction picture representation of $O$. This gives 
\begin{equation}
\int p([(\sigma,\mu),s])e^{-s} ds = \frac{\psi_{{\rm v}}\left(\mu\right)}{\psi_{{\rm v}}(\sigma)} \mathcal{G}^\tau_{\sigma\mu}\label{eq:pToG}
\end{equation}
From Eq.~\ref{eq:pToG} and Eq.~\ref{eq:TrueSteadyState}, we get the marginal distribution over the reptiles to be 
\begin{multline}
\int {\boldsymbol{\mathcal{W}}}(\boldsymbol{\mathcal{R}}) \prod_i ds_i \propto \\ \psi_{v}(\sigma_{1})\left[ \prod_{i=1}^{N-1} {{\mathcal{G}}}^{\tau}_{\sigma_{i}, \sigma_{i+1}} \right] \psi_{v}(\sigma_{N}) \propto \mathcal{W}(\mathcal{R}).
\end{multline}
In summary, the update scheme presented in Sec.~\ref{subsec:CTRQMC} constructs a Markov process over the space of $\boldsymbol{\mathcal{R}}$. Ignoring the direction and the weights from the samples from this distribution results in samples of reptiles $\mathcal{R}$ from the desired distribution $\mathcal{W}$ (we have assumed ergodicity of the Monte Carlo scheme over the configurations).

\section{Using complex-valued wavefunctions for sign-flip estimation\label{app:complexWF}}
\label{app:sign_change}
\begin{figure}
    \centering
    \includegraphics[width=\columnwidth]{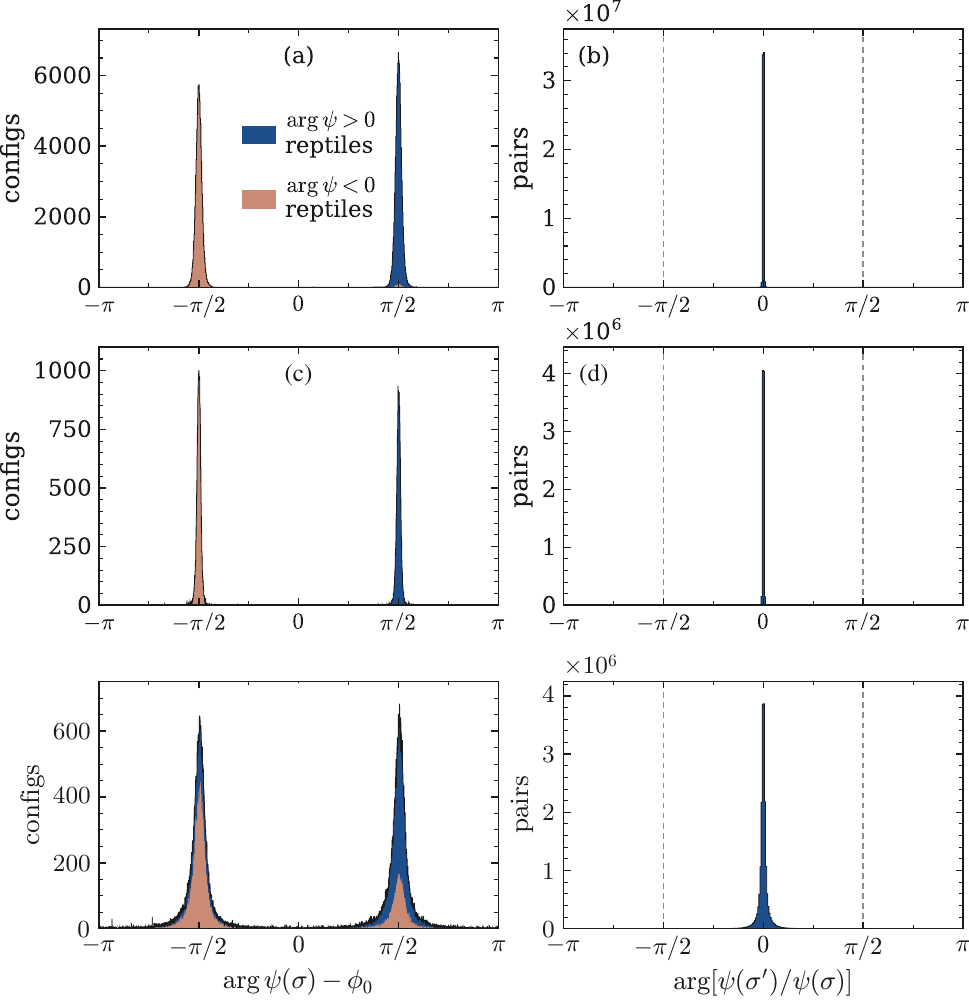}
    \caption{Analysis of sign consistency of the reptiles. Panels (a) and (b) show data from a collection of 64 reptiles in a $(L,V,\rm sector) {=} (32,0.5, B_2)$ fnCTRQMC calculation. Panels (c) and (d) show data from $(L,V,\rm sector) {=} (24,0.4, B_1)$ calculation. Panels (e) and (f) show data from $(L,V,\rm sector) {=} (24,0.5, B_1)$ but from an insufficiently trained wavefunction, but with energy expectation close to the minimum. (a), (c) and (e) show the frequency distribution of the phase of the wavefunction (modulo global constants) evaluated on states that reptiles pass through. The brown color distribution shows the phases of the wavefunction along all reptiles that initially started as negative; the blue started as positive. For the case shown in the bottom panels the reptiles tunnel to the opposite sign pocket through sequences of trajectories along which successive states phases differ by small amount but accumulate to $\pi$. 
    For $\gamma{=}0$ calculations, the reptiles should not change signs. (b,d,f) show the distribution of the phase of $-H_{\sigma\mu}\psi_v({\sigma})/\psi_v(\mu)$ for all states connected by the Hamiltonian to states $\sigma$ in the reptiles. Almost all such elements are nearly positive.~\label{fig:signExcurssions}}
\end{figure}
A GCNN with complex parameters can accurately represent real wavefunctions, as required for the fixed node methods, but small phase fluctuations may nevertheless remain in practice. GCNNs with real parameters produce real states but cannot represent the most general real states. In Sec.~\ref{sec:GCNNReality}, we showed that GCNNs of sufficient expressivity can represent arbitrary real wavefunctions in the nontrivial one-dimensional real irreps considered here, as well as positive wavefunctions in the trivial sector. These are sufficient for our purpose. However, for completeness we also test the possibility of using complex-parameter-GCNNs. 

General complex-parameter-GCNNs produce complex wavefunctions $\psi_v(\sigma){=}|\psi_v(\sigma)|e^{i\varphi(\sigma)}$ with an arbitrary global phase. For real wavefunctions $\varphi$ takes values $0$ or $\pi$ (modulo a $\sigma$-independent global phase). This is learned through energy minimization using a real Hamiltonian. 
Recall that in the implementation of the fixed-node method, the calculation of $s_{\sigma\sigma'}$ requires an evaluation of exact sign flips. In the implementation of the fixed-node method, when calculating $s_{\sigma\sigma'}$, we only need the relative phase $\Delta\varphi{=}\varphi(\sigma'){-}\varphi(\sigma)$ (the global phase cancels). Node crossing entries are identified as $\cos\Delta\varphi{<}0$ (since nonzero off-diagonal $H_{\sigma\sigma'}{=}{-}t$ is always negative in our model). Wavefunction ratios for $e_L$ are estimated as $\psi_v(\sigma')/\psi_v(\sigma)=\operatorname{sgn}(\cos\Delta\varphi)\,|\psi_v(\sigma')/\psi_v(\sigma)|$.

For $\gamma{=}0$, transitions where a sign flip happens are disallowed and compensated using $V_{\rm sf}$ (Eq.~\ref{eq:fixed_node_correction}). A key consequence is that the wavefunction amplitude's phase ($0$ or $\pi$ modulo a global constant) is a constant for configurations in each reptile's trajectory. In other words, each reptile is restricted to move within a nodal region. However, a poorly trained complex function $\psi_v$ can have regions where the phase of the wavefunction can gradually wind (instead of jumping from $0$ to $\pi$) such that $\cos\Delta\varphi$ always remains positive (i.e. connected states have $\Delta \varphi$ very small). Therefore, no flips are disallowed along such paths. However, across several allowed hops, phases accumulate, and reptiles can tunnel from positive pockets in configuration space to negative pockets. This is an artifact of using a complex wavefunction. 

Figure~\ref{fig:signExcurssions}(a,c,e) show the distribution of signs of states along trajectories for reptiles that initially started as positive/negative. The absence of a double peak (reptiles that started as positive does not visit opposite phases) in panels (a,c)  indicates that such anomalous tunneling is rare. Panels (e,f) correspond to a poorly trained wavefunction whose energy is near its optimum but the insufficient training makes its sign fluctuations have a weak tail (Fig.~\ref{fig:signExcurssions}(f)) that results in reptiles tunneling into opposite signed pockets (indicated by double peaks in both blue and brown histograms of Fig.~\ref{fig:signExcurssions}(e)). The energy expectation values obtained with the latter were marginally systematically lower than our correctly calculated estimates but within error-bars.

In summary, signs inferred from the relative phases between connected configurations do not necessarily correspond to a globally consistent assignment of signs to the configurations. A formulation where the complex wavefunction is projected to a real wavefunction can be a more robust approach. We performed a limited set of tests at $L{=}24$ using real-projected wavefunctions: $\psi_{v,{\rm real}}=|\psi_v|{\rm sgn}(\cos (\arg \psi_v - c))$ where $c$ is optimized by maximizing overlap of $\psi_{v,{\rm real}}$ and $\psi_{v}$. We did not see significant changes to the energies when the wavefunction was well-trained. These techniques may be used if one is forced to use complex parameter GCNNs to estimate energies. 

\paragraph*{Sign-flips: }Sign flips are rare (Fig.~\ref{fig:signExcurssions}b,d). The relevance of the sign flips can be estimated as follows. For each state $\sigma$ visited during the Gillespie algorithm (used to sample the CTMP trajectories) we track the number of off-diagonal connected elements of the Hamiltonian (which is the same as the number of flippable plaquettes $N_f$) as well as the number $N_{sf}$ of connected elements with a sign flip. 
This can be weighted by the time spent on the state $\sigma$ (another option would have been the time scale $1/R(\sigma)$) to obtain an estimate of the time spent by the reptile near the nodal regions. The ratio of the two quantities
\begin{equation}
f=\frac{\sum_i N_{sf}(\sigma_i)\delta t_i}{\sum_i N_{f}(\sigma_i)\delta t_i}
\end{equation}
where the sum includes the quantities logged during Gillespie sampling of the CTMP irrespective of whether the trajectory was accepted or not, can be used as a quantification of the fraction of time the reptile spends near a nodal region. The fraction $f$ measures the time spent near nodal regions, giving greater weight to configurations with a larger number of sign-changing connections and normalizing by the corresponding time weighted by the total number of available flips. $f$ was $10^{-3}-10^{-2}, 10^{-6}-10^{-5}$ and $10^{-7}-{10^{-6}}$ for $L=8$, $24$ and $32$ respectively for both complex and real networks and was only weakly dependent on $V$. The rarity of node crossings may explain the robustness of the estimates. It is also consistent with the better agreement between Jastrow-guided and GCNN-guided fnCTRQMC estimates at larger $L$ (Fig.~\ref{fig:gaps}).

\section{Tabulated energies in different symmetry sectors~\label{app:Tables}}
Here, we present the CTRQMC ground-state energies obtained in the $A_1$ sector as well as the estimated $B_1$ and $B_2$ symmetry sector gaps obtained using GCNN-guided fnCTRQMC. The statistical uncertainties, estimated using blocking method, are provided alongside the corresponding energy values. The trivial sector (global ground state) energies for $V=0.95,0.98$ and $L=36,40$ were obtained only using Jastrow-guided fnCTRQMC. Note that for $V\geq 0.8$ and small system sizes, the lowest energy state in each symmetry sector can be one from a nonzero winding sector. The gaps presented show the results within the 0-winding sector.

\clearpage

\bibliography{proj3refs}
\end{document}